\documentclass{article}
\usepackage{graphicx}
\usepackage{geometry}
\usepackage{hyperref}
\usepackage{amsmath, amsthm, amssymb, amsfonts}
\usepackage[normalem]{ulem}
\usepackage{mathtools}
\usepackage{physics}
\usepackage{booktabs}
\usepackage{graphicx}
\usepackage{tikz,circuitikz}
\usepackage{authblk}
\usepackage{fancyvrb}
\usepackage{enumitem}
\usepackage{verbatim}
\usepackage[dvipsnames]{xcolor}
\usepackage{todonotes}
\usepackage{multirow}
\usepackage{tikz-cd}
\usepackage{algorithm}
\usepackage{algorithmic}

\theoremstyle{definition}
\newtheorem{theorem}{Theorem}[section]

\newtheorem{proposition}[theorem]{Proposition}
\newtheorem{lemma}[theorem]{Lemma}
\newtheorem{definition}[theorem]{Definition}

\newtheorem{remark}[theorem]{Remark}

\newcommand{\R}{\mathbb{R}}
\newcommand{\D}{\mathcal{D}}

\newcommand{\cech}{\mathcal{C}}

\newcommand{\alphaA}{\mathcal{A}}
\newcommand{\ep}{\varepsilon}
\newcommand{\bigO}{\mathcal{O}}
\newcommand{\argmin}{\mathrm{argmin}}

\title{PL Dowker: Dowker persistent homology of point clouds witnessed by simplicial complexes}

\author[1]{David Lanners}
\author[2,3,4]{Adam Onus\footnote{Corresponding author: \href{adi.onus@ludwig.ox.ac.uk}{adi.onus@ludwig.ox.ac.uk}}}

\affil[1]{Durham Univeristy }
\affil[2]{Ludwig Institute for Cancer Research, Nuffield Department of Medicine, University of Oxford}
\affil[3]{Tumour Cell Biology Laboratory, The Francis Crick Institute}
\affil[4]{Mathematical Institute, University of Oxford}

\date{\today}

\begin{document}

\maketitle

\begin{abstract}
Dowker persistent homology is a persistent homology (PH) theory of relations, and has emerged as a promising tool to study the shape of interactions of pairs of point clouds.
However, modern data is often naturally represented by higher-dimensional structures such as lines and meshes, where point clouds only offer an approximation of the true data.
To address this, we introduce \verb|pl_dowker|: the first implementation of Dowker PH that supports a pair consisting of a point cloud and a geometric simplicial complex.
We show that the filtration can be computed by solving a manageable number of quadratic programs and distance queries, and demonstrate that our implementation is surprisingly efficient compared to existing methods which subsample from the geometric simplicial complex.
We also prove a new stability result for Dowker PH.
\end{abstract}

\section{Introduction}
In the field of topological data analysis (TDA), persistent homology (PH) has emerged as a powerful tool for computing qualitative features appearing in the shape of data.
The pipeline is simple: represent your data with a family of simplicial (or cubical, or CW) complexes across one or more parameters and compute PH to not only determine which cycles appear in the data at which parameters, but also how these cycles relate to each other when sweeping parameters.
Common applications take a finite point cloud and associate a distance-based filtration --- like Vietoris-Rips-, \v Cech- or alpha-complexes --- and compute PH, using cycles which persist over a long range of length scales to infer the underlying topology of the space the point cloud samples.
Similar methods are also used to study the shape of two (or more) datasets living in the same domain, and a popular choice among these is Dowker PH \cite{dowker1952homology,chowdhury2018functorial}.
Dowker PH is a PH theory of relations, and has been applied in recent years to study the shape of the interaction of pairs of point clouds.

To our knowledge, all existing implementations of Dowker PH only apply to point cloud datasets even though the theory generalises beyond this, and many modern data sets are more naturally represented by continuous (piecewise-linear) spaces such as simplicial or cubical complexes.
We therefore ask the question: how do you calculate Dowker PH when only one of the two datasets is a point cloud and the other is a piecewise-linear geometric object?
Two applications which motivate this are from spatial cancer biology.
\begin{enumerate}
    \item Interactions between cells and blood vessels during angiogenesis.
    \item Interactions between cells and proteins which form ``extracellular matrix'' (ECM).
\end{enumerate}
PH has been shown to be a good classifier of angiogenesis models \cite{nardini2021topological,mcdonald2026topological} and has also been shown to be a useful quantifier of ECM in cancer \cite{yoon2024deciphering}.
However, few tools have been applied in either domain to quantify the shape of interactions with surrounding cells --- especially ones which respect the natural representation of vasculature or ECM as lines or mesh.
These applications also motivate the harder problem of calculating Dowker PH between two continuous data sets.
The first layer of difficulty here is in even building an appropriate (finite) simplicial complex representing the Dowker complex, where the complexity of computing PH means that even discrete approximations are quickly infeasible to compute.

\paragraph*{Related Work.}
In recent years, Dowker PH has been applied to problems such as neural manifolds \cite{yoon2024tracking}, immune response to cancer \cite{stolz2024relational}, dynamic graphs and links \cite{li2024dynamic,choi2024revisiting} and word similarity \cite{huber2026exploring}.
As mentioned, the authors of \cite{yoon2024deciphering} also used PH and Dowker PH to study interactions between immune cells, cancer cells, and extracellular matrix in lung cancer, although this requires subsampling extracellular matrix.
To our knowledge, this is the closest application to applying Dowker PH to continuous datasets.

Other variations of Dowker PH include Zigzag Dowker PH \cite{li2025tmetanet}, Multispecies Dowker complexes \cite{de2026dowker,yoon2024tracking}, multiparameter Dowker PH \cite{hellmer2024density} and Dowker flag complexes \cite{huber2025flagifying}.
In Python, \verb|DowkerComplex| \cite{huber2025flagifying,git_DowkerComplex} and \verb|pyDowker| \cite{hellmer2024density,git_pyDowker} provide implementations of Dowker PH (and their relevant variations) which cover most use cases of Dowker complexes.
In Julia, there is also the \verb|dowker_persistence| module \cite{git_julia}.
To our knowledge, all existing implementations calculate Dowker PH (and their variants) as the ``row complex'' of a matrix (see Section~\ref{sec:Dowker-background}) and therefore can only be used for pairs of finite point clouds.

Other TDA-based approaches for multispecies datasets include mixup barcodes \cite{wagner2024mixup} and chromatic PH \cite{reani2023coupled,dimontesano2026chromatic}.
Chromatic PH is the most commonly used method due to its expressivity and comparatively fast implementations, although the three methods offer complementary information.
Applying chromatic PH and/or mixup barcodes to non-point-clouds should be more difficult than Dowker PH, although the authors of \cite{raichenko2026topological} recently used methods inspired by chromatic PH to study entanglement of neurons, ducts and vasculature in voxelated images of dorsal pancreas development.

\paragraph{Contributions.}
We introduce \verb|pl_dowker|, a Rust program with Python bindings which is the first implementation of Dowker PH for a pair consisting of a point cloud and a geometric simplicial complex.
In Section~\ref{sec:algorithm} we show that calculating the filtration for Dowker PH can be framed as a convex optimisation problem, and introduce Algorithm~\ref{alg:pl-dowker}, which is what we use to implement \verb|pl_dowker|.
In Section~\ref{sec:experiments} we then evaluate the performance of \verb|pl_dowker| across several experiments, in particular demonstrating impressive computation times compared to approximations which subsample from the geometric simplicial complex.
In Section~\ref{sec:background} we also introduce Theorem~\ref{thm:bottleneck}, a new stability result for Dowker PH.

\section{Background} \label{sec:background}
We recall some basic notation and results from persistent homology (PH) and Dowker PH, and direct the reader to \cite{otter2017roadmap} for more details about PH.

\subsection{Persistent homology}
Let $K$ denote a simplicial complex which may be either abstract or geometric.
For now, we assume that $K$ has finitely many vertices although many results apply more generally.
We denote simplices of $K$ by $\sigma=\{v_0,\dots,v_k\}$ where $v_0,\dots,v_k$ are the boundary vertices and say $\tau$ is a \emph{face} of $\sigma$ (and $\sigma$ is a \emph{coface} of $\tau$) if $\tau\subseteq \sigma$.
A \emph{filtration} on $K$ is a nested sequence of subcomplexes $(K_r)_{r\in \R}$ indexed by $\R$.
If the filtration is understood from context, we often simply write $K=(K_r)_{r\in \R}$.
We say that $f:K\to\R$ \emph{induces} a filtration on $K$ if $f$ is constant on (abstract) simplices, non-decreasing in dimension (i.e. $\sigma\subseteq \tau$ implies $f(\sigma)\leq f(\tau)$) and $K_{r}=f^{-1}((-\infty,r])$.
One typically works with a (finite) point cloud $X\subseteq \R^d$ and uses a distance-based filtration function of $K=\mathcal{P}(X)$ to study the underlying geometry and topology of $X$.
Examples of this include the \v Cech complex $\cech(X)$ and the alpha complex $\alphaA(X)$ --- see \cite[Section~5.2]{otter2017roadmap} for more details.
We specifically recall that the \v Cech complex of parameter $r$ is 
\[
\cech_r(X) = \left\{\sigma\subseteq X\,:\,\bigcap_{x\in\sigma}B_r(x)\neq\emptyset\right\}
\]
where $B_r(x)$ denotes a ball of radius $r$ centered at $x$.
A standard application of the Nerve Theorem \cite{bauer2023unified} shows that $\cech_r(X)\simeq \alphaA_r(X)$ are homotopy equivalent, and that these equivalences are functorial in the sense that they commute with inclusions induced by $r\leq t$ up to homotopy.

Fix a field $\mathbb{F}$.
Given a filtration $K=(K_r)_{r\in\R}$, the \emph{persistent homology} (PH) of $K$, denoted $PH_\bullet(K)$, is a sequence of $\mathbb{F}$-vector spaces and linear maps representing the homology features of $K$ and how these connect at different parameter values.
The standard Structure Theorem for PH \cite[Theorem~2.1]{zomorodian2005computing} proves that PH can be encoded by a multiset of intervals called a \emph{barcode}, where each interval (also called a \emph{bar}) records the \emph{birth} value and \emph{death} value of a homological feature appearing in the filtration.
Alternatively, the barcode can be represented as a \emph{persistence diagram}, with one point $(b,d)$ for each bar with birth $b$ and death $d$, as well as the diagonal line $y=x$ (representing homological features with simultaneous birth and death) counted with infinite multiplicity. 

Two key features of PH are homotopy invariance and stability.
If $K=(K_r)_{r\in\R}$ and $K'=(K'_r)_{r\in\R}$ are two filtrations where $K_r\simeq K'_r$ for each $r$ and the homotopies commute with inclusion maps up to homotopy, then $PH_\bullet(K)\cong PH_\bullet(K')$.
For example, this means $PH_\bullet(\cech(X))\cong PH_\bullet(\alphaA(X))$.
More generally, if $PD(K)$ and $PD(K')$ are persistence diagrams corresponding to $PH_\bullet(K)$ and $PH_\bullet(K')$ respectively, then stability bounds the differences in $PD(K)$ and $PD(K')$ by the differences 
in $K$ and $K'$.
Made concrete, define the \emph{bottleneck distance}, $d_B$, as
\[
d_B(PH_\bullet(K),PH_\bullet(K')) = \inf_{\gamma:PD(K)\xrightarrow{\cong}PD(K')}\max_{(b,d)\in PD(K)}\norm{\gamma(b,d)-(b,d)}_\infty
\]
where $\norm{(a,b)}_\infty=\max(|a|,|b|)$ and the infimum is taken over all bijections between $\gamma:PD(K)\xrightarrow{\cong}PD(K')$.
\emph{Bottleneck stability} of PH takes several forms (c.f. \cite{bauer2023unified}), and one which will be relevant is the following.
\begin{theorem}[Combinatorial Stability Theorem, \cite{cohen2006vines}] \label{thm:combinatorial-stability}
Suppose $f,g:K\to \R$ induce the filtrations $K_f$ and $K_g$. Then $d_B(PH_\bullet(K_f),PH_\bullet(K_g))\leq \norm{f-g}_\infty$ where $\norm{f-g}_\infty:=\max_{\sigma\in K}|f(\sigma)-g(\sigma)|$.
\end{theorem}
The bottleneck distance is the special $p=\infty$ case of the family of \emph{$p$-Wasserstein distances}, $d_p$.
For $1\leq p<\infty$ we always have $d_B(P,Q)\leq d_p(P,Q)\leq d_1(P,Q)$, so in this paper we will also use the $1$-Wasserstein distance to measure PH errors.
This is defined as follows;
\[
d_1(PH_\bullet(K),PH_\bullet(K')) = \inf_{\gamma:PD(K)\xrightarrow{\cong}PD(K')}\left(\sum_{(b,d)\in PD(K)}\norm{\gamma(b,d)-(b,d)}\right).
\]

\subsection{Dowker persistence} \label{sec:Dowker-background}
Dowker PH is a PH theory of relations of two sets, as opposed to that of just one simplicial complex or point cloud as described above.
\begin{definition}[\cite{dowker1952homology}]
Let $R\subseteq U\times V$ be a relation.
The \emph{Dowker complex} of $R$ is a simplicial complex with vertices in $U$ such that
\[
\D_R(U,V)=\{\sigma \subseteq U\,:\,\sigma\times\{v\}\subseteq R\text{ for some } v\in V \text{ and } |\sigma|<\infty\}.
\]
\end{definition}
Similarly, one defines $\D_R(V,U)$.
$\D_R(U,V)$ is sometimes called the Dowker sink complex of $R$ and $\D_R(V,U)$ the Dowker source complex (e.g. \cite{chowdhury2018functorial}).
If $U$ and $V$ are finite, then $R$ can be represented as a binary $|U|\times|V|$-matrix whose rows correspond to elements of $U$, columns correspond to elements of $V$, and whose $(u,v)$ entry is $1$ if and only if $(u,v)\in R$.
$\D_R(U,V)$ can be thought of as the ``row complex'' of this matrix --- the non-zero entries of each column describe a simplex (and all its faces) which are in $\D_R(U,V)$ --- and $\D_R(V,U)$ the respective ``column complex''.
The key insight of Dowker was that the homology of $\D_R(U,V)$ and $\D_R(V,U)$ are isomorphic, which has since been shown to be a homotopy equivalence.
\begin{theorem}[Dowker's Theorem]
$\D_R(U,V)\simeq \D_R(V,U)$ are homotopy equivalent  \cite{dowker1952homology,bjorner1995topological,brun2024dowker,yoon2024short}.
Moreover, this equivalence is functorial: if $R\subseteq R'\subseteq U\times V$ then the following diagram commutes \cite{chowdhury2018functorial,virk2021rips}
\[\begin{tikzcd}
	{\D_R(U,V)} && {\D_R(V,U)} \\
	\\
	{\D_{R'}(U,V)} && {\D_{R'}(V,U)}
	\arrow["\simeq", from=1-1, to=1-3]
	\arrow["{R\subseteq R'}", from=1-1, to=3-1]
	\arrow["{R\subseteq R'}", from=1-3, to=3-3]
	\arrow["\simeq", from=3-1, to=3-3]
\end{tikzcd}\]
\end{theorem}

\begin{figure}[ht]
    \centering
    \includegraphics[width=0.8\linewidth]{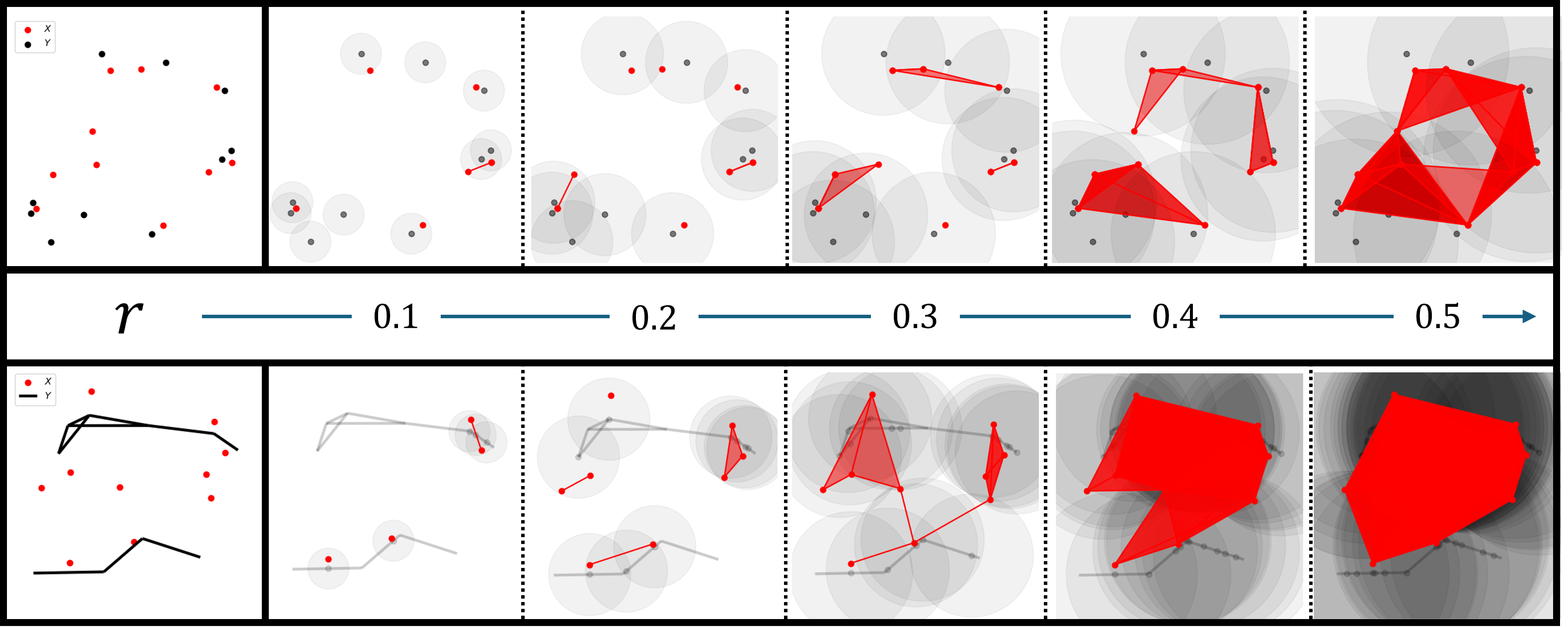}
    \caption{Two examples of distance-based Dowker complexes $\D_r(X,Y)$ (red) witnessed by $Y$ (black) for increasing values of $r$. Top: both $X$ and $Y$ (leftmost panel) are point clouds. Bottom: $X$ is a point cloud and $Y$ is a collection of line segments.}
    \label{fig:dowker-example}
\end{figure}

If $\sigma\times\{v\}\subseteq R$ then we say that $v\in V$ \emph{witnesses} $\sigma$ in $\D_R(U,V)$, and similarly if $\{u\}\times\tau\subseteq R$ we say that $u$ witnesses $\tau$ in $\D_R(V,U)$.
Dowker complexes offer natural distance-based filtrations by growing a search radius around witnesses.
If $X,Y\subseteq \R^d$ then the Dowker (sink) complex filtration is $\D(X,Y)=(\D_r(X,Y))_{r\in\R}$ where
\[
\D_r(X,Y)=\{\sigma\subseteq X\,:\,|\sigma|<\infty\text{ and }\exists y\in Y\text{ s.t. }\max_{x\in\sigma}\norm{x-y}\leq r  \}.
\]
This filtration is induced by a nested sequence of relations $R_r=\{(x,y)\,:\,\norm{x-y}\leq r\}$ so that $\D_r(X,Y):=\D_{R_r}(X,Y)$.
See Figure~\ref{fig:dowker-example} for two examples. 
Notice that $X$ and $Y$ need not be finite (let alone discrete) point clouds.
In particular, if $X$ is a finite point cloud but $Y=\R^d$ then 
\[
\D_r(X,\R^d) = \{\sigma\subseteq X\,:\,\min_{y\in \R^d}\max_{x\in\sigma}\norm{x-y}\leq r\} = \left\{\sigma\subseteq X\,:\,\exists y \in \bigcap_{x\in\sigma}B_r(x)\right\} = \cech_r(X).
\]
For any $Y\subseteq \R^d$ it also follows that $\min_{y\in \R^d}\max_{x\in\sigma}\norm{x-y}\leq \min_{y\in Y}\max_{x\in\sigma}\norm{x-y}$ and hence $\D_r(X,Y)\subseteq \cech_r(X)\simeq\alphaA_r(X)$.
Passing to PH, Dowker complexes also have several desirable properties:
\begin{itemize}
    \item Functoriality of Dowker's Theorem implies $PH_\bullet(\D(X,Y))\cong PH_\bullet(\D(Y,X))$.
    \item $PH_\bullet(\D(X,Y))$ is stable under perturbations of $X$ and $Y$.
    \item $PH_\bullet(\D(X,\R^d))= PH_\bullet(\cech(X))$ and more generally, for any $Y\subseteq \R^d$ the inclusion $\D_r(X,Y)\subseteq \cech_r(X)$ induces a natural map $PH_\bullet(\D(X,Y))\to PH_\bullet(\cech(X))$.
\end{itemize}
To our knowledge, the second claim (stability of PH) only appears in \cite{chowdhury2018functorial} and in \cite{brun2019sparse} for a restricted case when $Y=X$, although the techniques extend to the general case of (finite) pairs $X\neq Y$.
For completeness, we state (and prove in Appendix~\ref{app:bottleneck}) a slightly different form of stability in terms of the Hausdorff metric $d_H$ which allows non-finite sets.
\begin{theorem}[Dowker Bottleneck Stability] \label{thm:bottleneck}
Suppose $X,Y'\subseteq \R^d$ are finite and $X',Y\subseteq\R^d$ are compact.
Then
\[
d_B(PH_\bullet(\D(X,Y)),PH_\bullet(\D(X',Y'))\leq d_H(X,X')+d_H(Y,Y').
\]
\end{theorem}

\begin{remark}
In Theorem~\ref{thm:bottleneck}, $X'$ and $Y$ need not be finite as long as they are compact (so that extrema are always obtained).
The proof only requires $PH_\bullet(\D(X,Y))$, $PH_\bullet(\D(X,Y')$, $ PH_\bullet(\D(Y',X))$ and $PH_\bullet(\D(Y',X'))$ to have (well-defined) finite barcodes, so in theory we may also relax the assumption that $X$ and $Y'$ are finite.
\end{remark}

\section{A simplicial complex witnessing a point cloud} \label{sec:algorithm}
For the rest of this paper, $D$ denotes ambient dimension and $d$ denotes PH dimension.
Let $X\subseteq \R^D$ be a finite point cloud and $K\subseteq \R^D$ a compact geometric simplicial complex: we want to calculate $PH_\bullet(\D(X,K))\cong PH_\bullet(\D(K,X))$.
To do this, we must solve a series of min-max problems over infinite (compact) sets.

\subsection{What the Dowker filtration is not}
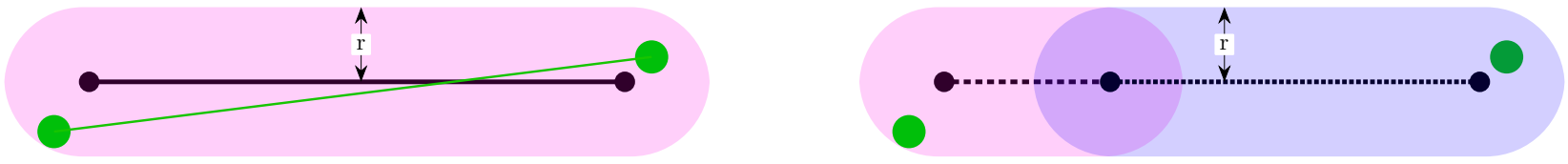
\begin{figure}[ht]
  \centering
  \vspace{-1cm}
  \resizebox{0.8\linewidth}{!}{%
    \begin{circuitikz}
        \tikzstyle{every node}=[font=\fontsize{10pt}{13.0pt}\selectfont]
        \draw [line width=2pt, {Circle[scale=1]}-{Circle[scale=1]}, short] (13.5,-12.875) -- (21.875,-12.875);
        \draw [ color={rgb,255:red,0; green,0; blue,0}, draw opacity=0 , fill={rgb,255:red,255; green,0; blue,230}, fill opacity=0.19, rounded corners = 33.8] (12.375,-11.75) rectangle (23,-14);
        \draw [ color={rgb,255:red,0; green,0; blue,0}, draw opacity=0 , fill={rgb,255:red,0; green,191; blue,10}, fill opacity=1] (13.125,-13.625) circle (0.25cm);
        \draw [ color={rgb,255:red,0; green,0; blue,0}, draw opacity=0 , fill={rgb,255:red,0; green,191; blue,10}, fill opacity=1] (22.125,-12.5) circle (0.25cm);
        \draw [ color={rgb,255:red,0; green,0; blue,0}, draw opacity=0, line width=2pt, short] (18.625,-9.375) -- (18.625,-9.375);
        \draw [ color={rgb,255:red,0; green,0; blue,0}, draw opacity=0, line width=2pt, short] (19.375,-15.625) -- (19.375,-15.625);
        \draw [ color={rgb,255:red,22; green,197; blue,0}, draw opacity=1, line width=1pt, short] (13.125,-13.625) -- (22.125,-12.5);
        \draw [ color={rgb,255:red,0; green,0; blue,0}, draw opacity=0, short] (19.375,-9.25) -- (19.375,-9.25);
        \draw  (25.875,-8.125) circle (0cm);
        \draw [line width=2pt, {Circle[scale=1]}-, densely dashed] (26.375,-12.875) -- (28.875,-12.875);
        \draw [ color={rgb,255:red,0; green,0; blue,0}, draw opacity=0 , fill={rgb,255:red,255; green,0; blue,230}, fill opacity=0.19, rounded corners = 33.8] (25.25,-11.75) rectangle (30.125,-14);
        \draw [ color={rgb,255:red,0; green,0; blue,0}, draw opacity=0 , fill={rgb,255:red,0; green,191; blue,10}, fill opacity=1] (26,-13.625) circle (0.25cm);
        \draw [ color={rgb,255:red,0; green,0; blue,0}, draw opacity=0 , fill={rgb,255:red,0; green,191; blue,10}, fill opacity=1] (35,-12.5) circle (0.25cm);
        \draw [ color={rgb,255:red,0; green,0; blue,0}, draw opacity=0, line width=2pt, short] (31.5,-9.375) -- (31.5,-9.375);
        \draw [ color={rgb,255:red,0; green,0; blue,0}, draw opacity=0, line width=2pt, short] (32.875,-14) -- (32.875,-14);
        \draw [ color={rgb,255:red,0; green,0; blue,0}, draw opacity=0, line width=2pt, short] (32.875,-13.875) -- (32.875,-13.875);
        \draw [ color={rgb,255:red,0; green,0; blue,0}, draw opacity=0 ] (32.625,-13.375) -- (32.625,-13.375) -- (32.625,-13.375) -- (32.625,-13.375) -- cycle;
        \draw [line width=2pt, {Circle[scale=1]}-{Circle[scale=1]}, densely dotted] (28.875,-12.875) -- (34.75,-12.875);
        \draw [ color={rgb,255:red,0; green,0; blue,0}, draw opacity=0 , fill={rgb,255:red,22; green,0; blue,255}, fill opacity=0.19, rounded corners = 33.8] (27.875,-11.75) rectangle (35.875,-14);
        \draw [{Stealth[scale=1.5]}-{Stealth[scale=1.5]}, ] (17.75,-12.875) -- (17.75,-11.75)node[pos=0.5, fill={rgb,255:red,255; green,255; blue,255}, fill opacity=1, text opacity=1, inner xsep=0.080cm, inner ysep=0.085cm, rounded corners=0.020cm, text=black, text opacity=1]{r};
        \draw [{Stealth[scale=1.5]}-{Stealth[scale=1.5]}, ] (30.75,-12.875) -- (30.75,-11.75)node[pos=0.5, fill={rgb,255:red,255; green,255; blue,255}, fill opacity=1, text opacity=1, inner xsep=0.080cm, inner ysep=0.085cm, rounded corners=0.020cm, text=black, text opacity=1]{r};
    \end{circuitikz}
  }%
  \caption{When $K_{abs}$ has one edge (left, solid black line), the green edge connecting the green vertices is in $\D_r(X,K_{abs})$, but after retriangulating into two edges (right, dotted and dashed lines) this is no longer the case.}
  \label{fig:not-dowker}
\end{figure}

To avoid unnecessary confusion, we first make clear what $\D(X,K)$ is not.
It is important that $K$ is a \emph{geometric} simplicial complex.
If we were to take the abstract simplicial complex $K_{abs}$, then $\sigma\in\D_r(X,K_{abs})$ if all points in $\sigma$ are within an $r$-neighbourhood of a fixed simplex $\tau\in K_{abs}$.
The difference is subtle, and amounts to solving a max-min problem instead of a min-max problem: $\sigma\in\D(X,K)$ if $\sigma$ is contained in an $r$-ball of \emph{a common point inside} the geometric simplex $\tau$, as opposed to a union of all $r$-balls.
Therefore, $\D(X,K)$ and $\D(X,K_{abs})$ can have significantly different filtration values.
$\D(X,K_{abs})$ is also not stable to perturbations of (the geometric set) $K$ since filtration values are highly susceptible to the triangulation.
See Figure~\ref{fig:not-dowker} for an example.

Similarly, $\D(X,K)$ is not a distance-to-shape type filtration $\mathcal{S}(X,K)$, where the filtration value of $\sigma$ is $\max_{x\in\sigma}d(x,K)$.
Now, $\sigma\in\mathcal{S}_r(X,K)$ if all $x\in\sigma$ are within distance $r$ from \emph{any} simplex $\tau_x$ of $K_{abs}$ (where unlike $\D_r(X,K_{abs})$, $\tau_x$ need not be the same for each $x$).
Both $\D(X,K)$ and $\mathcal{S}(X,K)$ are stable to perturbations of $K$, but $\mathcal{S}(X,K)$ is particularly unenlightening\footnote{Such filtrations are more common over pre-defined simplicial complexes instead of point clouds.} since $\mathcal{S}_r(X,K)$ has at most a single connected component born at $\min_{x\in X}d(x,K)$.
See again the left part of Figure~\ref{fig:not-dowker} for an example.

\subsection{Why not subsample?}
One way to approximate $\D(X,K)$ is to ``densely'' sample $K$ by a finite point cloud $Y$, since Theorem~\ref{thm:bottleneck} guaranties that $PH_\bullet(\D(X,Y))$ is a good approximation to $PH_\bullet(\D(X,K))$ if $d_H(Y,K)$ is small.
This can be computationally feasible even if $|Y|$ is large, because $Y$ is only explicitly used to compute the filtration of $\D(X,Y)$ and not to compute PH.
Calculating PH up to dimension $d$ requires all simplices of dimension at most $d+1$, of which there are $\bigO(|X|^{d+2})$.
For each $\sigma\in \D(X,K)$ with $\dim(\sigma)\leq d+1$ (so that $|\sigma|\leq d+2$) we compare $\bigO((d+2)|Y|)$ distances for each $\sigma$ to calculate $\min_{y\in Y}\max_{x\in\sigma}\norm{x-y}$, and so the total time complexity of the filtration is $\bigO((d+2)|Y||X|^{d+2})$.
In practice, $d=\bigO(1)$ is small, so we can ignore the leading term $d+2$.
In comparison, the standard PH algorithm's complexity\footnote{For $d=0$, one can achieve significant speed-ups by using a union-find algorithm \cite[Chapter~VII.2]{edelsbrunner2010computational}.} is bounded by matrix multiplication in the number of simplices \cite{morozov2024persistent}: $\bigO(|X|^{(d+2)\omega})$  (where $\omega\approx 2.37$).
As long as $|Y|=o\left(\frac{1}{d+2}|X|^{(d+2)(\omega-1)}\right)$, the PH computation asymptotically dominates.
That being said, there are some drawbacks of subsampling we wish to highlight.
\begin{itemize}
    \item This is inherently only an approximation of $PH_\bullet(\D(X,K))$.
    \item The number of points needed to guarantee $d_H(Y,K)<\ep$ is $\bigO\left(\frac{1}{\ep^{\dim(K)}}\right)$, and finding an optimal sample is NP-complete \cite{megiddo1990complexity}.
    \item If $X$ and $Y$ are \emph{both} subsampled from simplicial complexes, then we cannot avoid that the sample size of $X$ directly contributes to the PH computation complexity.
\end{itemize}

\subsection{An approach with semi-linear programming} \label{sec:how-to-solve}
We take another approach, which calculates the \emph{exact} filtration values of $\D(X,K)$ up to numerical error and avoids the blow-up of the size of $Y$ by introducing a series of semi-linear programs.
In this section we use several terms and results from \cite{vandenberghe2004convex}.

To find the filtration value for a simplex $\sigma\in \D(X,K)$ with $\sigma\subseteq X$, we need to find a point on $K$ that minimises the maximum distance to all points in $\sigma$.
Any $y_\sigma \in \argmin_{y\in K}\max_{x\in\sigma}\norm{x-y}$ must lie on a maximal simplex $\tau$ of $K$, so our goal is to find $y_{\sigma,\tau}\in\argmin_{y\in \tau}\max_{x\in\sigma}\norm{x-y}$ and $r_{\sigma,\tau} = \min_{y\in \tau}\max_{x\in\sigma}\norm{x-y}$.
Then, the filtration value is the minimum $r_{\sigma,\tau}$ over all maximal simplices $\tau$ of $K$.

Since $\tau$ generally does not have orthogonal edges, a change of basis is useful to find $y_{\sigma,\tau}$.
If $\dim(\tau)=k$, let $V_\tau$ be the $D\times (k+1)$ matrix whose columns are coordinates of the vertices of $\tau$ and let $\lambda_\tau\in[0,1]^{k+1}$ be the coordinates of $\tau$ (which sum to $1$) so that $y_{\sigma,\tau} = V_\tau\lambda_\tau$.
Finding $r_{\sigma,\tau}$ is equivalent to solving the following optimisation problem,
\begin{equation} \label{eq:socp}
\begin{aligned}
& \text{minimise} & & r \\
& \text{subject to} & & \norm{x-V_\tau\lambda_\tau} \leq r \quad \forall x\in \sigma \\
& & & \lambda_\tau \geq \mathbf{0},\quad\mathbf{1}^T\lambda_\tau = 1.
\end{aligned}
\end{equation}

In Problem~\ref{eq:socp}, $\mathbf{0}$ and $\mathbf{1}$ denote the vectors of all zeros and ones (respectively) in $\R^{k+1}$, and $\lambda_\tau \geq \mathbf{0}$ is the restriction that all coordinates of $\lambda_\tau$ are non-negative.
Importantly, Problem~\ref{eq:socp} is well-posed and has a unique solution, which we prove in Appendix~\ref{app:well-posed}.
\begin{lemma} \label{lem:well-posed}
Problem~\ref{eq:socp} is well-posed, with a unique solution.
\end{lemma}
Problem~\ref{eq:socp} is a second-order cone program, which is a well-studied subclass of semidefinite programming, although for our purposes we now show that this can be further simplified.
In what follows, we denote (abstract) simplices of $\D(X,K)$ by set brackets $\{\bullet\}$ and (geometric) simplices of $K$ by square brackets $[\bullet]$ to minimise confusion.

\subsubsection{When \texorpdfstring{$\tau$}{tau} is a vertex}
When $\tau=[v]$ is a vertex, $r_{\sigma,\tau}$ is simply a maximum of norms: $r_{\sigma,[v]}=\max_{x\in\sigma}\norm{x-v}$.

\subsubsection{Distance from \texorpdfstring{$\tau$}{tau} to a point}
When $\sigma=\{x\}$ is a vertex in $\D(X,K)$ we reduce to Problem~\ref{eq:dist-to-point}.

\begin{equation} \label{eq:dist-to-point}
\begin{aligned}
& \text{minimise} & & \norm{x- V_\tau\lambda_\tau} \\
& \text{subject to} & & \lambda_\tau \geq \mathbf{0},\quad\mathbf{1}^T\lambda_\tau = 1.
\end{aligned}
\end{equation}
Finding the minimum distance from a point to a convex polytope is a linear-programming problem which has been well-studied, with notable works by Wolfe~\cite{wolfe1976finding} and Gilbert, Johnson \& Keerthi~\cite{gilbert1988fast} still widely applicable today. 
We solve this program directly with an approach motivated by \cite{Woop2026RenderKit}; iterating over all faces of $\tau$ in increasing dimension to find the point $y_{\{x\},\tau}$ on $\tau$ which is closest to $x$.
If $\dim(\tau)=2$ the algorithm is essentially identical, and for higher dimensions we na\"ively generalise these methods.
We make no claims about the optimality of this approach, just that it is fit for purpose in low dimensions.

\begin{figure}[ht]
  \centering
  \resizebox{0.8\linewidth}{!}{
    \begin{circuitikz}
      \tikzstyle{every node}=[font=\fontsize{14.4pt}{18.7pt}\selectfont]
      \draw [ color={rgb,255:red,10; green,2; blue,201}, draw opacity=1 , line width=2pt ] (20,-17) -- (8.75,-17) -- (16.25,-9.5) -- cycle;
      \draw [ color={rgb,255:red,10; green,2; blue,201}, draw opacity=1 , line width=2pt ] (42.5,-17) -- (35,-17) -- (27.5,-9.5) -- cycle;
      \draw [line width=1pt, dotted] (20,-19.875) -- (20,-17);
      \draw [line width=1pt, dotted] (8.75,-19.875) -- (8.75,-17);
      \draw [line width=1pt, dotted] (42.5,-19.875) -- (42.5,-17);
      \draw [line width=1pt, dotted] (35,-19.875) -- (35,-17);
      \draw [line width=1pt, dotted] (20,-17) -- (22.5,-15.75);
      \draw [line width=1pt, dotted] (8.75,-17) -- (6.75,-15);
      \draw [line width=1pt, dotted] (42.5,-17) -- (43.75,-14.5);
      \draw [line width=1pt, dotted] (16.25,-9.5) -- (18.75,-8.25);
      \draw [line width=1pt, dotted] (16.25,-9.5) -- (14.25,-7.5);
      \draw [line width=1pt, dotted] (33,-19) -- (35,-17);
      \draw [line width=1pt, dotted] (25.5,-11.5) -- (27.5,-9.5);
      \draw [line width=1pt, dotted] (27.5,-9.5) -- (28.75,-7);
      \draw [ color={rgb,255:red,0; green,0; blue,0}, draw opacity=0 , fill={rgb,255:red,10; green,2; blue,201}, fill opacity=1] (8.75,-17) circle (0.375cm);
      \draw [ color={rgb,255:red,0; green,0; blue,0}, draw opacity=0 , fill={rgb,255:red,10; green,2; blue,201}, fill opacity=1] (8.75,-17) circle (0cm);
      \draw [ color={rgb,255:red,0; green,0; blue,0}, draw opacity=0 , fill={rgb,255:red,10; green,2; blue,201}, fill opacity=1] (20,-17) circle (0.375cm);
      \draw [ color={rgb,255:red,0; green,0; blue,0}, draw opacity=0 , fill={rgb,255:red,10; green,2; blue,201}, fill opacity=1] (16.25,-9.5) circle (0.375cm);
      \begin{scope}[overlay]
        \clip (20,-17) -- (8.75,-17) -- (16.25,-9.5) -- cycle;
        \begin{scope}[even odd rule]
          \clip (8.5,-17.2) rectangle (20.2,-9.3) (8.75,-17) circle (0.375cm);
          \clip (8.5,-17.2) rectangle (20.2,-9.3) (20,-17) circle (0.375cm);
          \clip (8.5,-17.2) rectangle (20.2,-9.3) (16.25,-9.5) circle (0.375cm);
          \fill[fill={rgb,255:red,38; green,38; blue,235}, fill opacity=0.35] (8.5,-17.2) rectangle (20.2,-9.3);
          \draw[color={rgb,255:red,10; green,2; blue,201}, draw opacity=1, line width=2pt] (20,-17) -- (8.75,-17) -- (16.25,-9.5) -- cycle;
          \draw[color={rgb,255:red,0; green,0; blue,0}, draw opacity=0] (8.75,-17) circle (0.375cm);
          \draw[color={rgb,255:red,0; green,0; blue,0}, draw opacity=0] (20,-17) circle (0.375cm);
          \draw[color={rgb,255:red,0; green,0; blue,0}, draw opacity=0] (16.25,-9.5) circle (0.375cm);
        \end{scope}
      \end{scope}
      \draw [ color={rgb,255:red,0; green,0; blue,0}, draw opacity=0 , fill={rgb,255:red,10; green,2; blue,201}, fill opacity=1] (27.5,-9.5) circle (0.375cm);
      \draw [ color={rgb,255:red,0; green,0; blue,0}, draw opacity=0 , fill={rgb,255:red,10; green,2; blue,201}, fill opacity=1] (35,-17) circle (0.375cm);
      \draw [ color={rgb,255:red,0; green,0; blue,0}, draw opacity=0 , fill={rgb,255:red,10; green,2; blue,201}, fill opacity=1] (42.5,-17) circle (0.375cm);
      \begin{scope}[overlay]
        \clip (42.5,-17) -- (35,-17) -- (27.5,-9.5) -- cycle;
        \begin{scope}[even odd rule]
          \clip (27.3,-17.2) rectangle (42.7,-9.3) (27.5,-9.5) circle (0.375cm);
          \clip (27.3,-17.2) rectangle (42.7,-9.3) (35,-17) circle (0.375cm);
          \clip (27.3,-17.2) rectangle (42.7,-9.3) (42.5,-17) circle (0.375cm);
          \fill[fill={rgb,255:red,38; green,38; blue,235}, fill opacity=0.35] (27.3,-17.2) rectangle (42.7,-9.3);
          \draw[color={rgb,255:red,10; green,2; blue,201}, draw opacity=1, line width=2pt] (42.5,-17) -- (35,-17) -- (27.5,-9.5) -- cycle;
          \draw[color={rgb,255:red,0; green,0; blue,0}, draw opacity=0] (27.5,-9.5) circle (0.375cm);
          \draw[color={rgb,255:red,0; green,0; blue,0}, draw opacity=0] (35,-17) circle (0.375cm);
          \draw[color={rgb,255:red,0; green,0; blue,0}, draw opacity=0] (42.5,-17) circle (0.375cm);
        \end{scope}
      \end{scope}
      \draw [line width=2pt, {Stealth[round,scale=1.5]}-, short] (12.375,-13.125) -- (11,-11.75);
      \draw [line width=2pt, {Stealth[round,scale=1.5]}-, short] (8.375,-17.25) -- (6.75,-18.125);
      \draw [line width=2pt, {Stealth[round,scale=1.5]}-, short] (34.875,-17.375) -- (34.25,-19);
      \draw [line width=2pt, {Stealth[round,scale=1.5]}-, short] (20.375,-17.25) -- (22.125,-18.25);
      \draw [line width=2pt, {Stealth[round,scale=1.5]}-, short] (16.375,-9.125) -- (16.75,-7.375);
      \draw [line width=2pt, -{Stealth[round,scale=1.5]}, short] (14.375,-19) -- (14.375,-17.125);
      \draw [line width=2pt, -{Stealth[round,scale=1.5]}, short] (38.75,-19) -- (38.75,-17.125);
      \draw [line width=2pt, {Stealth[round,scale=1.5]}-, short] (18.25,-13.25) -- (20.25,-12.25);
      \draw [line width=2pt, -{Stealth[round,scale=1.5]}, short] (44.75,-17.875) -- (43,-17.125);
      \draw [line width=2pt, {Stealth[round,scale=1.5]}-, short] (27.125,-9.125) -- (25.625,-8);
      \draw [line width=2pt, {Stealth[round,scale=1.5]}-, short] (35,-13.125) -- (36,-11.375);
      \draw [line width=2pt, -{Stealth[round,scale=1.5]}, short] (29.625,-14.875) -- (31.125,-13.375);
    \end{circuitikz}
  }
  \caption{How to project a point $x$ onto a triangle $\tau$: project onto the plane of the triangle; if this does not land in $\tau$, then determine which region segmented by dotted lines contains $x$ and project onto the face of $\tau$ indicated by the arrow in this region.}
  \label{fig:point-to-splx}
\end{figure}
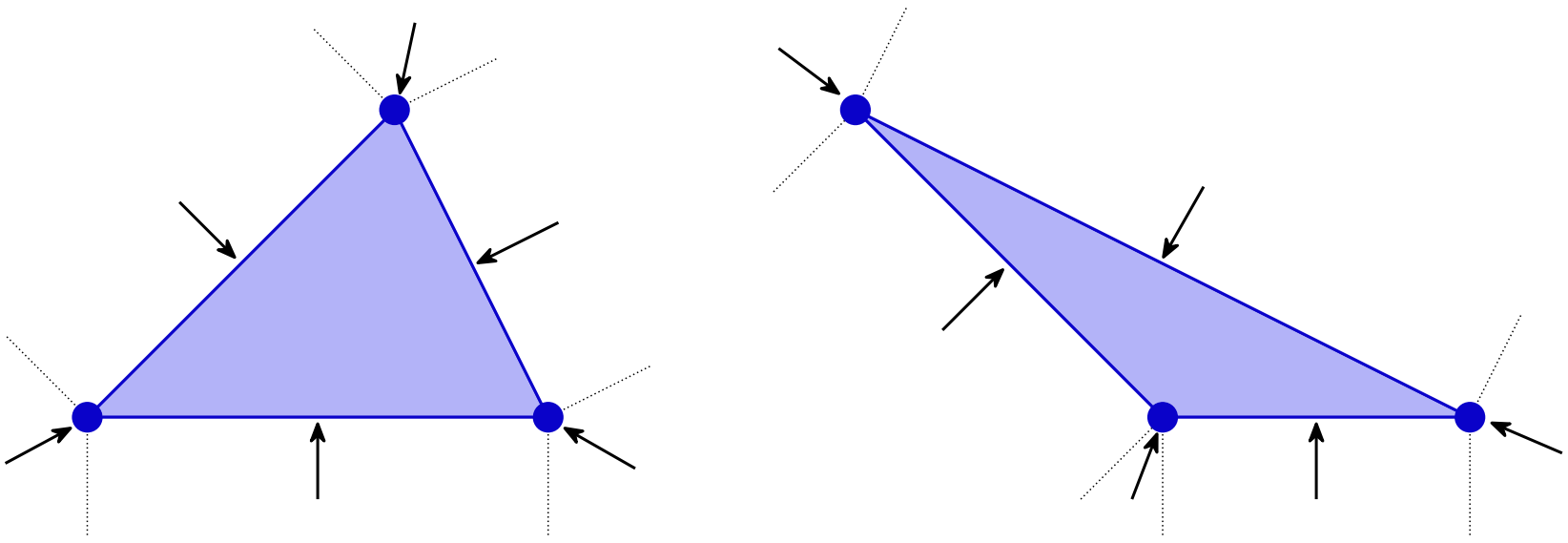

Suppose $\tau=[v_0,\dots,v_{k}]$ with $\dim(\tau)=m$.
For each $v_i$, we query all dimension~1 faces $[v_i,v_j]$ of $\tau$ containing $v_i$.
If for all $j\neq i$, the projection of $x$ onto the line $\ell_{i,j}=\mathrm{span}([v_i,v_j])$ spanned by $[v_i,v_j]$ either coincides with $v_i$ or \emph{does not} lie in the same connected component of $\ell_{i,j}\setminus\{v_i\}$ as $v_j$, then $y_{\{x\},\tau}=v_i$.
In practice, this involves calculating the signs of several dot products and checking that $v_i$ is the closest vertex of $\tau$ to $x$ and that no projection of $x$ lands in $\tau$.
This finds all points in the regions pointing to vertices in Figure~\ref{fig:point-to-splx} and sets $y_{\{x\},\tau}$ as the corresponding vertex.

For other faces $[v_{i_0},\dots,v_{i_l}]$ of $\tau$, we first write $x^\tau$ to be the projection of $x$ onto the affine linear space $P_{i_0,\dots,i_l}=\mathrm{span}([v_{i_0},\dots,v_{i_l}])$ spanned by $[v_{i_0},\dots,v_{i_l}]$.
If $x^\tau\in [v_{i_0},\dots,v_{i_l}]$ then we query all faces $[v_{i_0},\dots,v_{i_l},v_{i_{l+1}}]$ of $\tau$ for which $i_{l+1}\not\in \{i_0,\dots,i_l\}$.
If for all such $v_{i_{l+1}}$, the projection of $x$ onto $P_{i_0,\dots,i_{l+1}}=\mathrm{span}([v_{i_0},\dots,v_{i_{l+1}}])$ lies in $P_{i_0,\dots,i_l}$ or \emph{does not} lie in the same connected component of $P_{i_0,\dots,i_l,i_{l+1}}\setminus P_{i_0,\dots,i_l}$ as $v_{l+1}$, then we set $y_{\{x\},\tau}=x^\tau$.
In practice, this involves one matrix multiplication and then calculating the signs of several dot products, and checks that $[v_{i_0},\dots,v_{i_l}]$ is the closest face when projecting $x$ onto $\mathrm{span}(\tau)$.
For example, this process finds all points in the regions pointing to edges in Figure~\ref{fig:point-to-splx} and sets $y_{\{x\},\tau}$ as the orthogonal projection of $x$ onto the corresponding edge.

If this process does not terminate at any proper face of $\tau$, we then set $y_{\{x\},\tau}$ as the projection of $x$ onto $\mathrm{span}(\tau)$, and we are guaranteed that $y_{\{x\},\tau}\in\tau$.
Finally, we may calculate $r_{\sigma,\tau}=\norm{x-y_{\{x\},\tau}}$.
In the case $\tau=[v_0,v_1]$ is an edge, this process even reduces to a single line equation avoiding an explicit change of basis:
\begin{equation}
y_{\{x\},\tau} = v_0 + \max\left(0,\min\left(1,\frac{(x-v_0)\cdot(v_1-v_0)}{\norm{v_1-v_0}^2}\right)\right)\cdot(v_1-v_0).
\label{eq:edge-vertex}
\end{equation}

\subsubsection{The general case}
When $\dim(\sigma)>0$, we can reduce Problem~\ref{eq:socp} to a constrained least squares program with an active-set approach.
We make this explicit with the following result, which we prove in Appendix~\ref{app:solutions}.

\begin{proposition} \label{prop:solutions}
Suppose $y_{\sigma,\tau}=\argmin_{y\in \tau}\max_{x\in\sigma}\norm{x-y}$ with $\dim(\tau) = k$ and $\dim(\sigma)=n$.
Then at least one of the following must be true:
\begin{itemize}
    \item For some $x'\in\mathrm{argmax}_{x\in\sigma}\norm{x-y_{\sigma,\tau}}$, the unique closest point on $\tau$ to $x'$ is $y_{\sigma,\tau}$.
    \item There exists $x_0,\dots,x_{k'}\in\sigma$ with $1\leq k'\leq \min(k,n)$ such that $y_{\sigma,\tau}=V_\tau\lambda_\tau$ for the unique solution $\lambda_\tau$ of the following quadratic program
\end{itemize}
\begin{equation} \label{eq:qp}
\begin{aligned}
& \text{minimise} & & \frac{1}{2}\lambda_\tau^T(V_\tau^T V_\tau)\lambda_\tau - (V_\tau^Tx_0)^T\lambda_\tau \\
& \text{subject to} & & (x_i-x_0)^TV_\tau \lambda_\tau = \frac{1}{2}\left(\norm{x_i}^2-\norm{x_0}^2\right) \quad \forall i=1,\dots,k' \\
& & & \lambda_\tau \geq \mathbf{0},\quad\mathbf{1}^T\lambda_\tau = 1.
\end{aligned}
\end{equation}
\end{proposition}

In the special case $\tau=[v_0,v_1]$ is an edge, the problem again simplifies to a single line after checking subcases.
We first find $y_{\{x'\},\tau}$ for all $x'\in\sigma$, and if $x'\in\mathrm{argmax}_{x\in\sigma}\norm{x-y_{\{x'\},\tau}}$ then $y_{\sigma,\tau}=y_{\{x'\},\tau}$ and we are done.
Otherwise, there must be a pair $x_0,x_1\in\sigma$ for which $y_{\sigma,\tau}$ is determined by the solution to Problem~\ref{eq:qp}.
Writing $V_\tau\lambda_\tau=y_{\tau}$, Problem~\ref{eq:qp} is equivalent to minimising $\norm{x_0-y_\tau}^2$ subject to the constraints that $y_{\tau}\in\tau$ and $\norm{x_0-y_\tau}=\norm{x_1-y_\tau}$.
Consider the set $E=\{y\,:\,\norm{y-x_0}=\norm{y-x_1}\}$ of all points equidistant to $x_0$ and $x_1$.
If $E\cap\tau=\emptyset$, then without loss of generality $\norm{y-x_0}>\norm{y-x_1}$ for all $y\in \tau$ and therefore Problem~\ref{eq:qp} is ill-posed and we choose a different pair.
If $\tau\subseteq E$ then all points on $\tau$ are equidistant to both $x_0$ and $x_1$, so $y_{\sigma,\tau}=y_{\{x_0\},\tau}$ which is already covered in the first step.
Otherwise, $E$ and $\tau$ must intersect transversely at a single point.
This point is exactly 
\begin{equation}
y_{\sigma,\tau} = v_0 + \frac{\norm{x_1-v_0}^2-\norm{x_0-v_0}^2}{2(x_1-x_0)\cdot(v_1-v_0)}\cdot (v_1-v_0).
\label{eq:edge-general}
\end{equation}

\subsection{Algorithm} \label{sec:the-algorithm}
In Algorithm~\ref{alg:pl-dowker} we use the notation $\mathcal{P}^n(X)$ to denote all subsets of $X$ of exactly $n$ elements, and $\mathcal{P}^{\leq n}(X)$ to denote all non-empty subsets of $X$ with at most $n$ elements.
When constructing the filtration, we repeatedly solve Problem~\ref{eq:dist-to-point} and/or Problem~\ref{eq:qp}, but do not specify any specific algorithm to do this.
In practice, we solve these equations with the methods discussed in Section~\ref{sec:how-to-solve}, and use Clarabel \cite{Clarabel_2024} to solve convex optimisation problems numerically.

\begin{algorithm}[ht]
\caption{Piecewise-linear Dowker filtration}
\label{alg:pl-dowker}
	\begin{algorithmic}
	\REQUIRE Point cloud $X$, Geometric simplicial complex $K$, Maximum PH dimension $d$
	\ENSURE $f$: the filtration function of $(d+1)$-skeleton of Dowker complex $\D(X,K)$

    \STATE $\left(f:\mathcal{P}^{\leq d+2}(X)\to\R\cup\{\infty\}\right)\gets (\sigma\mapsto\infty)$
    \STATE $\mathbb{M} \gets \text{Maximal simplices of } K$
    \FOR{$\tau\in M$}
        \STATE $\mathbb{A}_\tau\gets\emptyset$
        \STATE $\left(f_\tau:\mathcal{P}^{\leq d+2}(X)\to\R\cup\{\infty\}\right)\gets (\sigma\mapsto\infty)$
        \FOR{$n=0,\dots,\min(\dim(\tau),d+1)$}
            \FOR{$\sigma=\{x_0,\dots,x_n\}\in\mathcal{P}^{n+1}(X)\setminus\mathbb{A}_\tau$}
                \IF{$n=0$}
                    \STATE $y_{\sigma,\tau}\gets V_\tau \lambda_\tau$ with $\lambda_\tau$ the unique solution to Problem~\ref{eq:dist-to-point}
                \ELSE
                    \STATE $y_{\sigma,\tau}\gets V_\tau \lambda_\tau$ with $\lambda_\tau$ the unique solution to Problem~\ref{eq:qp} (with $k'=n$)
                \ENDIF
                \STATE $f_\tau(\sigma)\gets \norm{x_0-y_{\sigma,\tau}}$
                \IF{$n<d+1$}
                    \STATE $\mathbb{S}_\sigma\gets\{x'\in X\setminus\sigma\,:\,\norm{x'-y_{\sigma,\tau}}\leq f(\sigma)\}$
                    \FOR{$\sigma'=\{x_{n+1},\dots,x_m\}\in \mathcal{P}^{\leq d+1-n}(\mathbb{S}_\sigma)$}
                        \STATE $f_\tau(\{x_0,\dots,x_n,x_{n+1},\dots,x_m\})\gets f_\tau(\sigma)$
                        \STATE $\mathbb{A}_\tau\gets \mathbb{A}_\tau\cup\{\{x_0,\dots,x_n,x_{n+1},\dots,x_m\}\}$
                    \ENDFOR
                \ENDIF
            \ENDFOR
        \ENDFOR
        \FOR{$\sigma\in\mathcal{P}^{\leq d+2}(X)$}
            \STATE $f(\sigma)\gets\min(f(\sigma),f_\tau(\sigma))$
        \ENDFOR
    \ENDFOR
\end{algorithmic}
\end{algorithm}

Algorithm~\ref{alg:pl-dowker} calculates $\D(X,K)$ with two key ideas: finding ``critical witnesses'' on $K$ and treating $\D(X,K)$ as the minimum of lower-star filtrations.
For each maximal geometric simplex $\tau$, we loop over all simplices of $\D(X,K)$ (all elements of $\mathcal{P}^{\leq d+2}(X)$ if calculating PH up to dimension $d$) from lowest to highest dimension.
For a simplex $\sigma=\{x_0,\dots,x_n\}\in\D(X,K)$ we first solve Problem~\ref{eq:dist-to-point} or Problem~\ref{eq:qp} depending on the dimension of the simplex to get the ``critical witness'' $y_{\sigma,\tau}$ on $\tau$.
We then store the filtration value for $\sigma$ as $f_\tau(\sigma)=\norm{x_0-y_{\sigma,\tau}}$ and ``sweep'' over $X\setminus \sigma$ to find points closer to $y_{\sigma,\tau}$ than $x_0$, which we store in a set $\mathbb{S}_\sigma$.
Next, we assign a filtration value of $\norm{x_0-y_{\sigma,\tau}}$ to all cofaces of $\sigma$ with vertices in $\mathbb{S}_\sigma$ and store these in $\mathbb{A}_\tau$ so we do not loop over these later.
This takes into account that $\D(X,\{y_{\sigma,\tau}\})$ is a lower-star filtration determined entirely by filtration values of vertices.
Proposition~\ref{prop:solutions} guarantees that any simplex not directly added to the filtration must be caught while sweeping one of its proper faces. 
Specifically, any $\sigma'=\{x_0',\dots,x_n'\}$ not added directly to the filtration will either be added while sweeping from one of its vertices (if Case~1 of Proposition~\ref{prop:solutions} applies) or while sweeping from a proper face $\{x_{i_0},\dots,x_{i_{k'}}\}$ with $k'<n$ (Case~2 of Proposition~\ref{prop:solutions}).
After exhausting all simplices of $\D(X,K)$, we update the full filtration $f=\min(f,f_\tau)$.
After looping over all of $\mathbb{M}=\{\text{maximal simplices }\tau \text{ of }K\}$ this computes the true filtration $f$ of $\D(X,K)$. 
\begin{remark}
Identifying critical witnesses makes Algorithm~\ref{alg:pl-dowker} computationally feasible, but quickly sweeping cofaces makes the algorithm practically feasible.
In practice, the majority of simplices are added to the filtration during the sweeping step.
\end{remark}

Algorithm~\ref{alg:pl-dowker} could also support parallel algorithms with GPU hardware in several ways.
Most obviously, the outer loop (over maximal geometric simplices $\tau$) is embarrassingly parallelisable if we calculate $f$ by minimising over $f_\tau$ after the loop instead of internally.
Secondly, computing all distances and adding all cofaces during sweeping are both easy to parallelise.
Thirdly, we can parallelise the loop over $\mathcal{P}^{n+1}(X)$ for each $n$ since in any iteration we only interact with a single $n$-dimensional simplex $\sigma$ and potentially its non-trivial cofaces (of dimension at least $n+1$), although some care must be taken in degenerate cases where two simplices sweep the same coface at the same filtration value.
We leave this for future work.

\begin{remark}
In Algorithm~\ref{alg:pl-dowker}, the only property we use about a simplex is that it is convex and compact, and therefore all ideas generalise to polyhedral complexes.
Converting a simplicial complex to a polyhedral complex would reduce the (combinatorial) size of $K$ and therefore offer useful computational benefits.
For the specific case of axis-aligned cubical complexes, there are further benefits gained by invoking orthogonality.
We leave these improvements for future work.
\end{remark}

\paragraph*{Algorithm Complexity.}
Suppose $X,K\subseteq \R^D$, let $M$ be the number of maximal simplices of $K$, and let $d$ be the maximum PH dimension to calculate.
We assume that $D=\bigO(1)$ and $d=\bigO(1)$ are small. 
The outer loop of Algorithm~\ref{alg:pl-dowker} is over all maximal simplices, contributing a factor of $\bigO(M)$ to time and space.
Looping over all $n$ and all elements of $\mathcal{P}^{n+1}(X)$ contributes a factor of $\bigO(|X|^{d+2})$ to time and space.
For the innermost loop, we have three contributions.
First, if $n=0$, then Problem~\ref{eq:dist-to-point} can be solved in constant time 
and space.
If $n>0$, then a solution to Problem~\ref{eq:qp} with tolerance $\ep$ can be computed in $\bigO(\log\left(\frac{1}{\ep}\right))$ time 
and constant space, which can be improved to constant time independent of $\ep$ if $\tau$ is a vertex or edge.
Second, computing distances from the witness point to the remaining points of $X$ and storing these points contributes $\bigO(|X|)$ time and space, and we only need to do this step when $n<d+1$, which is for $\bigO(|X|^{d+1})$ iterations in total.
Third, sweeping cofaces can add up to $\bigO(|X|^{d+1})$ simplices to the filtration, but this is paid forward by storing them in $\mathbb{A}_\tau$ so that we do not loop over the same simplices in future iterations.
Therefore, the contribution is subsumed by the second loop.
After completing the interior loops and before repeating the outer loop, we update the full filtration function.
Doing so requires $\bigO(|X|^{d+2})$ time and space complexity.
Combined, Algorithm~\ref{alg:pl-dowker} has time complexity
\[
\bigO\left(M|X|^{d+2}\log\left(\frac{1}{\ep}\right)\right)
\]
and space complexity $\bigO(M + |X|^{d+2})$.
If $\dim(K)\leq 1$, time complexity improves to $\bigO\left(M|X|^{d+2}\right)$ which is equivalent to the complexity when subsampling method if $|Y|=\bigO(M)$.

\section{Experiments} \label{sec:experiments}
We have implemented Algorithm~\ref{alg:pl-dowker}, and our package \verb|pl_dowker| is available at  \url{https://github.com/somepineapple98/PL-dowker} along with code and data from our experiments, which were performed on a 2026 Dell Pro 14 Plus PB14250 equipped with an Intel Core Ultra 7 268V, 2200Mhz processor (8 cores) and 32 GB RAM.
For more details about our implementation and experiment designs, see Appendix~\ref{app:experiments}.

\subsection{Comparison with \v Cech PH} \label{sec:accuracy-expriments}
To verify the accuracy of our implementation, we first tested \verb|pl_dowker| for a random point cloud on $[0,1]^D$ relative to a triangulation $K$ of $[0,1]^D$  for $D\in\{2,3,4,5,6\}$.
Theoretically, $PH_\bullet(\D(X,K))=PH_\bullet(\mathcal{C}(X))\cong PH_\bullet(\alphaA(X))$, and we could verify this experimentally.
For $N=100$ points in $D=2$ and PH up to dimension 1 in 1000 simulations, we found $d_1(PH_\bullet(\D(X,K)),PH_\bullet(\alphaA(X)))$ was in the range $[2.0\times10^{-12},1.5\times 10^{-7}]$ with median $3.0\times 10^{-11}$ and bottleneck distances were even lower; a range of $[2.7\times10^{-13},1.5\times10^{-7}]$ and median $1.6\times 10^{-11}$.
For $D=3$ and for PH up to dimension 2 in a further 250 simulations, we found similar upper bounds, but the lower bound and median increased by an order of magnitude.
We also saw similar 1-Wasserstein and bottleneck distances in simulations for $d=4$ with $N=50$ points, $D=5$ with $N=30$ points and $D=6$ with $N=20$ points, where in all simulations we calculated PH up to dimension $D-1$.
The maximum bottleneck distance is comparable to Clarabel's default $10^{-8}$ tolerance for unscaled solutions (see \cite[Section~2.6]{Clarabel_2024}), and reducing the tolerance (variables \verb|tol_gap_rel| and \verb|tol_gap_abs| in the Clarabel solver) was directly proportional to reducing the bottleneck distance, confirming the accuracy of our implementation up to numerical error.

For $D=2$, we found that $20-30\%$ of (abstract) edges and $85-90\%$ of (abstract) triangles were usually caught while sweeping over any simplex in $K$.
This resulted in massive speed-ups: on average, calculating filtrations directly took $3-7\mu s$ for each vertex (with distance-to-point calculations) and $20-35\mu s$ for other simplices (using Clarabel's numerical solve), whereas sweeping and adding cofaces to the filtration took less than $0.5\mu s$ each.
As $D$ increased, slightly more edges were caught while sweeping and slightly fewer triangles, and $98-99\%$ of tetrahedra and over $99.99\%$ of 4-simplices were caught by sweeping.
The average sweep time remained below $0.5\mu s$, but filtration computation times slightly increased.
For completeness, we also checked the computation time for the special case of filtrations from edges of $K$ (taken from a subsequent experiment) where we can use linear algebra instead of solving a quadratic program: it took $1.5-3\mu s$ to directly compute filtrations of vertices and edges, and \emph{all} higher-dimensional simplices are caught while sweeping cofaces of a vertex or edge.

\subsection{Points and lines} \label{sec:lines-experiments}
We next conducted experiments on \verb|pl_dowker| for Dowker complexes $\D(X,G)$ where $G$ is a graph and compared the computational performance to computing $\D(X,Y_\ep)$ for $Y_\ep$ and a $\frac{\ep}{2}$-dense point sample of $G$ (i.e. $Y_\ep\subseteq G$ and $d_H(Y_\ep,G)\leq \frac{\ep}{2}$).

\begin{figure}[ht]
    \centering
    \includegraphics[width=0.26\linewidth]{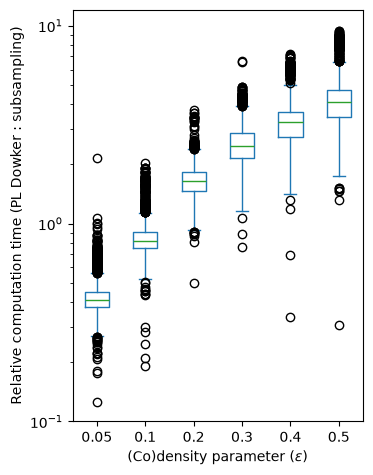}
    \includegraphics[width=0.415\linewidth]{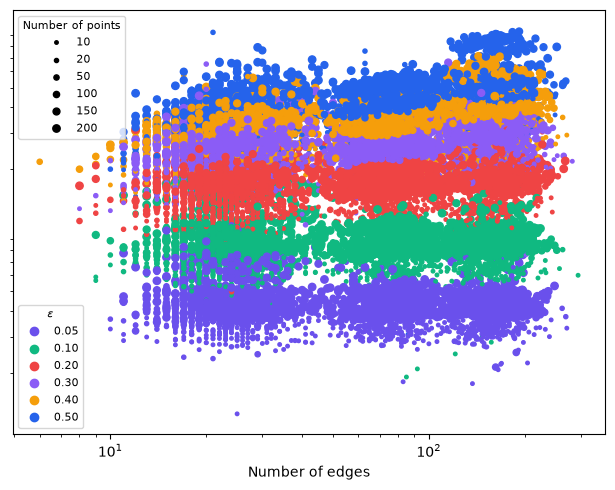} \\
    \includegraphics[width=0.35\linewidth]{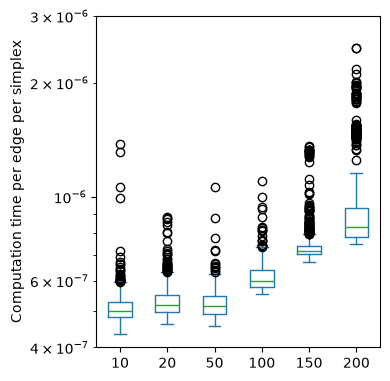}
    \includegraphics[width=0.35\linewidth]{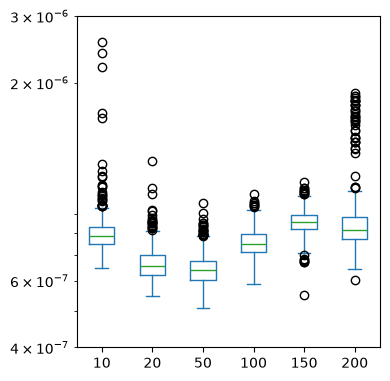}
    \caption{Computation times of the filtration of $\D(X,G)$ compared to $\D(X,Y_\ep)$ for simulations in $\R^2$. Top: the ratio of times for $\D(X,G)$ relative to $\D(X,Y_\ep)$ for fixed (co)density parameter $\ep$ (left) and for the number of edges in $G$ (right), where the marker size and colour of data are the number of points in $X$ and value of $\ep$ in each simulation. Bottom: mean filtration computation times per (abstract) simplex per (geometric) edge for all calculations of $\D(X,G)$ (left) and all calculations of $\D(X,Y_{0.1})$ for fixed $\ep=0.1$ (right).}
    \label{fig:graph-computation-time}
\end{figure}

In Figure~\ref{fig:graph-computation-time} we show computation times from 21600 simulations in $\R^2$.
The ratio of computation time for \verb|pl_dowker| to generate a filtration relative to subsampling depends mainly on $\ep$ between simulations and appears independent of the number of edges (in all simulations, $G$ has between 6 and 294 edges).
The relative computation time is also mostly independent of the number of points in $X$, although it is slightly larger when $|X|=200$ and slightly smaller when $|X|=10$, suggesting performance deteriorates as $|X|$ increases compared to subsampling.
This is confirmed by the computation time per (geometric) edge per (abstract) simplex.
We believe this is due to inefficiently storing simplices added to the filtration during sweeping, which we plan to address in a future release.
In contrast, we were surprised to find that for $\ep\leq 0.1$ the computation time was comparable, or even up to a factor of 2 faster, using our approach compared to subsampling from edges.
These simulations sampled $\gtrsim 10$ points per edge on average, which aligns with the computation speed of the least densely sampled simulations ($\ep=0.5$), which were approximately a factor of 5 slower in our method when sampling an estimated $\sim 2$ points per edge.

\begin{figure}[ht]
    \centering
    \includegraphics[width=0.35\linewidth]{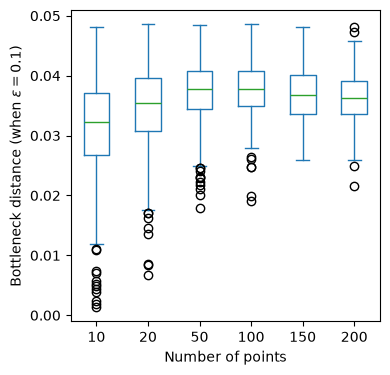}
    \includegraphics[width=0.35\linewidth]{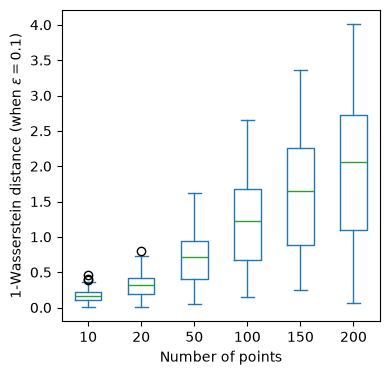}
    \caption{Bottleneck (left) and 1-Wasserstein distance (right) between $PH_\bullet(\D(X,G))$ and $PH_\bullet(\D(X,Y_{0.1}))$ against the number of points in $X$ for simulations in $\R^2$.}
    \label{fig:graph-computation-error}
\end{figure}

In Figure~\ref{fig:graph-computation-error} we show examples of the PH computation error between the two methods from 3600 simulations in $\R^2$ when sampling with $\ep=0.1$.
The bottleneck distance $d_B(PH_\bullet(\D(X,G)),PH_\bullet(\D(X,Y_\ep)))$ was firmly bounded by $\frac{\ep}{2}$ (as theoretically guaranteed) and on average tended to be distributed around $\frac{\ep}{3}$.
On the other hand, $d_1(PH_\bullet(\D(X,G)),PH_\bullet(\D(X,Y_\ep)))$ tended to increase approximately linearly with the number of points in $X$.

We repeated these experiments for 7200 simulations in $\R^3$, calculating PH up to dimension 2 for a reduced number of simulations.
While there were fewer edges in any given simulation (due to different distributions of distances in 3 dimensions), we observed that most trends for relative computation time and PH error were practically identical.
See Figure~\ref{fig:graph-computation-time-3d} and Figure~\ref{fig:graph-computation-error-3d} in Appendix~\ref{app:points-to-lines}.

\subsection{Points and simplicial complexes} \label{sec:points-to-simplicial}
We next compared the performance of \verb|pl_dowker| in calculating $\D(X,K)$ for $K$ a geometric simplicial complex compared to $\D(X,Y_\ep)$ for $Y_\ep$ an approximate $\ep$-dense\footnote{Note that $\ep$ now relates to the \emph{radius} of balls centered at sampled points whereas in Section~\ref{sec:lines-experiments} it was the \emph{diameter}.} point sample of $K$ generated by Sobol sequences, calculating PH up to dimension 1.

\begin{figure}[ht]
    \centering
    \includegraphics[width=0.258\linewidth]{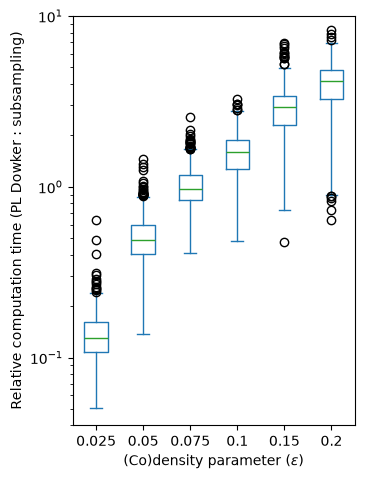}
    \includegraphics[width=0.42\linewidth]{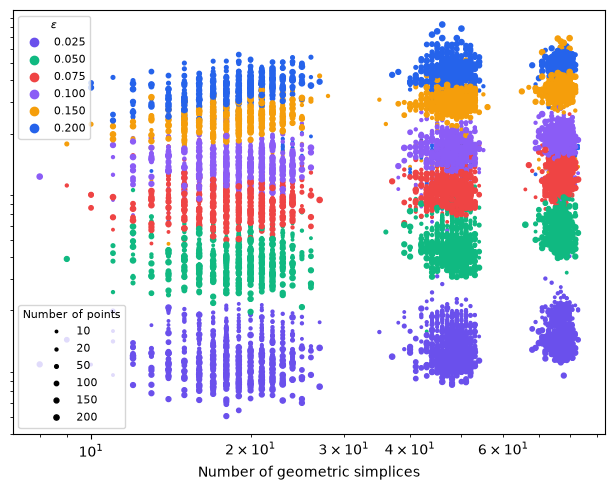} \\
    \includegraphics[width=0.35\linewidth]{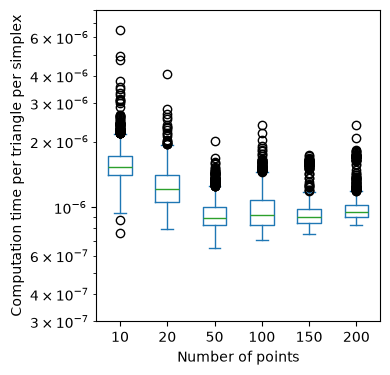}
    \includegraphics[width=0.35\linewidth]{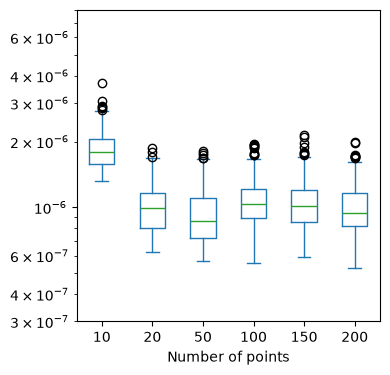}
    \caption{Computation times of the filtration of $\D(X,K)$ compared to $\D(X,Y_\ep)$ for simulations in $\R^2$. Top: the ratio of times for $\D(X,K)$ relative to $\D(X,Y_\ep)$ for fixed density parameter $\ep$ (left) and for the number of edges in $G$ (right), where the marker size and colour of data are the number of points in $X$ and value of $\ep$ in each simulation. Bottom: mean filtration computation times per (abstract) simplex per (geometric) triangle for all calculations of $\D(X,K)$ (left) and all calculations of $\D(X,Y_{0.075})$ for fixed $\ep=0.075$ (right).}
    \label{fig:2d-simplicial-computation-time}
\end{figure}

In Figure~\ref{fig:2d-simplicial-computation-time} we show the computation times for \verb|pl_dowker| compared to subsampling a 2-dimensional alpha complex $K$ from 10800 simulations in $\R^2$.
Qualitatively, the results are very similar to Section~\ref{sec:lines-experiments} --- the main difference was that for fixed $\ep$ and fixed size of $X$, the ratio of computation times increased with more geometric triangles.
This was an artefact of the experiment design, because triangles of $K$ do not overlap (unlike in Section~\ref{sec:lines-experiments}), so when there are more triangles in a fixed region, they will each have smaller area and fewer points will therefore be sampled for $Y_\ep$.
We observed that for simulations with $\ep\lesssim 0.075$, the computation time of \verb|pl_dowker| was comparable to, or faster than the subsampling method.
These again correspond to simulations with an estimated $\gtrsim 10$ points per (geometric) simplex being sampled, indicating that the additional computation time required to solve quadratic programs compared to Section~\ref{sec:lines-experiments} is cancelled out by the additional time required to generate $Y_\ep$.
This is reflected in the bottom of Figure~\ref{fig:2d-simplicial-computation-time}, where computation times per (geometric) triangle per (abstract) simplex for both \verb|pl_dowker| and the subsampling method are both up to double that of the bottom of Figure~\ref{fig:graph-computation-time}.
Note that we do not see computation times increasing for larger $X$ like in Figure~\ref{fig:graph-computation-time}, because the time taken to solve quadratic programs dominates any contribution from inefficiently storing swept simplices.

\begin{figure}[ht]
    \centering
    \includegraphics[width=0.35\linewidth]{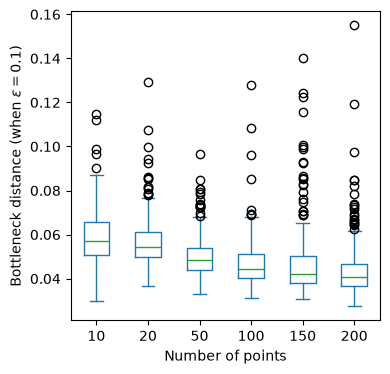}
    \includegraphics[width=0.35\linewidth]{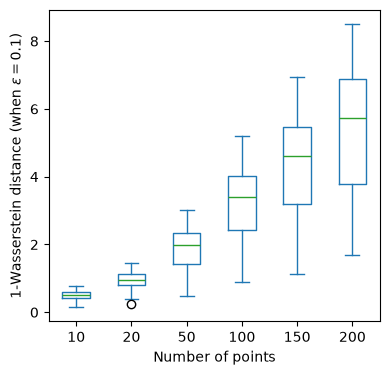}
    \caption{Bottleneck (left) and 1-Wasserstein distances (right) between $PH_\bullet(\D(X,K))$ and $PH_\bullet(\D(X,Y_{0.1}))$ against the number of points in $X$ for simulations in $\R^2$.}
    \label{fig:2d-simplicial-computation-error}
\end{figure}

In Figure~\ref{fig:2d-simplicial-computation-error} we show examples of the PH computation error between the two methods from 3600 simulations in $\R^2$ when sampling with $\ep=0.1$.
Bottleneck distances are roughly bounded by $\ep$ and have a median error of $\sim\frac{\ep}{2}$, although these relative values are much larger than in Figure~\ref{fig:graph-computation-error} and were even able to exceed $\ep$ due to the quasirandom sampling method.
We observed that $1$-Wasserstein distances again grew approximately linearly in the number of (abstract) simplices in the Dowker complex, and errors also tended to be larger when there were more (geometric) triangles in $K$.

We repeated these experiments for 7200 simulations in $\R^3$ (again, only calculating PH up to dimension 1) for a different set of filtration parameters.
We observed much of the same trends as for $\R^2$ but found that \verb|pl_dowker| was only comparable to, or faster than, simulations with a greater number of sampled points per geometric tetrahedron (estimated $\gtrsim 15$).
This is likely due to slower computation times and fewer simplices being swept by (geometric) tetrahedra compared to (geometric) triangles, as reported in Section~\ref{sec:accuracy-expriments}, so the added cost of solving more quadratic programs is not entirely cancelled out by the added sampling time.
See Figure~\ref{fig:3d-simplicial-computation-time} and Figure~\ref{fig:3d-simplicial-computation-error} in Appendix~\ref{app:points-to-simplicial}.

\section{Conclusion}
In this paper, we introduced \verb|pl_dowker|, which is the first implementation of Dowker PH which supports non-point clouds as an input.
Our implementation follows Algorithm~\ref{alg:pl-dowker} with two key components: solving a quadratic program to compute a filtration value for a simplex, and then sweeping all cofaces added at the same time in the filtration.
Our method takes approximately the same computation time as sampling 10 points per geometric simplex (with scope for further optimisation) and is inherently more accurate, but in practice a hybrid approach may be best: using \verb|pl_dowker| directly when computing distances to simplices which are ``large'' to reduce error and approximating ``small'' simplices as points to reduce computation time when the error from sampling will be relatively small.

\paragraph*{Future Directions.}
The immediate next steps are to implement various improvements suggested in Section~\ref{sec:the-algorithm} and Section~\ref{sec:lines-experiments}, before benchmarking this method on experimental medical data.
In terms of theory, the natural next goal is to develop a pipeline for computing Dowker PH between pairs of continuous spaces, i.e. where both $X$ and $K$ are simplicial (or polyhedral) complexes.
This is currently limited by even discretising the problem to begin with.
We believe that the bottleneck in this theory will be in efficiently describing the ``critical points'' on $X$ in a similar way to how we find critical witnesses on $K$ in Algorithm~\ref{alg:pl-dowker}.
Developing this theory will likely overlap with other distance-based filtrations not directly covered by Dowker PH, such as flooding filtrations \cite{nardini2021topological}.
There is also the separate direction of how to better scale Dowker PH (\verb|pl_dowker| or otherwise) to large datasets, as currently it is difficult to compute for more than a couple hundred points in a reasonable time frame.

\paragraph{Speculative Applications.}
To conclude, we also offer two theoretical applications that our methods offer which we believe will be of general interest.
\begin{enumerate}
    \item[1.] Multiparameter Dowker PH between points and a probability distribution.
\end{enumerate}
The choice of fixed $K$ often comes from simplices appearing above some threshold in a distribution.
In such cases, $\D(X,K)$ permits a multiparameter filtration which can be studied with multiparameter PH.
For example, $K$ may be superlevel sets of a (discretised) probability distribution, and it would be interesting to use Dowker PH to see how $X$ interacts with this distribution.

\begin{enumerate}
    \item[2.] Comparing data of different sampling densities. 
\end{enumerate}
If $Y$ and $Y'$ are finite point clouds, then the density of $Y$ and $Y'$ can greatly affect birth and death values of $PH_\bullet(\alphaA(Y))$ and $PH_\bullet(\alphaA(Y'))$, making it difficult to tell if they are from the same distribution.
If both \emph{are} in fact sampled from the same distribution, then for a small range of values of $r$ we would still expect $K_r=\alphaA_r(Y)$ and $K'_r=\alphaA_r(Y')$ to look geometrically similar.
We would expect $d_B(PH_\bullet(\cech(K_r)),PH_\bullet(\cech(K'_r)))$ to be small in this case, and since $\cech_r(K_r)=\D(K_r,\R^d)$, our methods may offer a way to quantify this hypothesis.

\section*{Acknowledgements}
AO thanks Helen Byrne for helping inspire this project, and Primo\v z Skraba for some helpful discussions about the programming aspects of this work.
AO is supported by The Mark Foundation for Cancer Research Aspire Award grant 24-023-ASP.

\bibliographystyle{plainurl}
\bibliography{bib}

\appendix

\section{Proofs} \label{app:proofs}
\subsection{Proof of Theorem~\ref{thm:bottleneck}} \label{app:bottleneck}
\begin{proof}
First, observe that the triangle inequality and Dowker's Theorem together imply
\begin{align*}
d_B(PH_\bullet(\D(X,Y)),PH_\bullet(\D(X',Y')) \leq d_B(PH_\bullet(&\D(X,Y)),PH_\bullet(\D(X,Y')) \\
+ & d_B(PH_\bullet(\D(X,Y')),PH_\bullet(\D(X',Y')) \\
 = d_B(PH_\bullet(&\D(X,Y)),PH_\bullet(\D(X,Y')) \\
+ & d_B(PH_\bullet(\D(Y',X)),PH_\bullet(\D(Y',X')).
\end{align*}
By symmetry of the last line, it suffices to show that $d_B(PH_\bullet(\D(X,Y)),PH_\bullet(\D(X,Y'))\leq d_H(Y,Y')$.

To this end, suppose $f_Y,f_{Y'}:\mathcal{P}(X)\to \R$ are filtration functions corresponding to $\D(X,Y)$ and $\D(X,Y')$.
That is, $f_Z(\sigma)=\min_{z\in Z}\max_{x\in\sigma}\norm{x-z}$ for any finite $\sigma\subseteq X$, where $Z$ is either $Y$ or $Y'$.
Then for any $y\in Y$ we have
\begin{align*}
f_{Y'}(\sigma)=\min_{y'\in Y'}\max_{x\in\sigma}\norm{x-y'} & \leq \min_{y'\in Y'}\max_{x\in\sigma}\left(\norm{x-y}+\norm{y-y'}\right) \\
& \leq \min_{y'\in Y'}\max_{x\in\sigma}\norm{x-y} + \min_{y'\in Y'}\max_{x\in\sigma}\norm{y-y'} \\
& = \max_{x\in\sigma}\norm{x-y} + \min_{y'\in Y'}\norm{y-y'}.
\end{align*}
We recognise $\min_{y\in Y'}\norm{y-y'}=\mathrm{dist}(y,Y')$ which is bounded above by $d_H(Y,Y')$ independent of $y$, and choosing any $y\in Y$ which minimises $\max_{x\in\sigma}\norm{x-y}$ returns $f_Y(\sigma)$.
This means $f_{Y'}(\sigma)\leq f_Y(\sigma)+d_H(Y,Y')$, and a symmetric argument implies $f_{Y}(\sigma)\leq f_{Y'}(\sigma)+d_H(Y,Y')$, so we must have $|f_Y(\sigma)-f_{Y'}(\sigma)|\leq d_H(Y,Y')$.
But this is true for all $\sigma$, so $\norm{f_Y-f_{Y'}}_\infty\leq d_H(Y,Y')$ and Theorem~\ref{thm:combinatorial-stability} completes the proof.
\end{proof}

\subsection{Proof of Lemma~\ref{lem:well-posed}} \label{app:well-posed}
\begin{proof}
Writing  $r_{\sigma} = \max_{x\in\sigma}\norm{x-V_\tau\lambda_\tau}$, Problem~\ref{eq:socp} is the epigraph form of the optimisation problem
\begin{equation*}
\begin{aligned}
& \text{minimise} & & \max_{x\in\sigma}\norm{x-V_\tau\lambda_\tau} \\
& \text{subject to} & & \lambda_\tau \geq \mathbf{0}, \quad \mathbf{1}^T\lambda_\tau = 1.
\end{aligned}
\end{equation*}
This is in turn equivalent to minimising $\max_{x\in\sigma}\norm{x-V_\tau\lambda_\tau}^2$ subject to the same constraints.
Now for each $x\in \sigma$, the function $f_x:\lambda_\tau\mapsto\norm{x-V_\tau\lambda_\tau}^2$ is continuous and strictly convex.
Therefore, $\max_{x\in\sigma}f_x$ is also continuous and strictly convex.
Moreover, the constraints $\lambda_\tau \geq \mathbf{0}$ and $\mathbf{1}^T\lambda_\tau = 1$ means $\lambda_\tau$ is an element of the standard $p$-simplex, which is compact and convex.
Compactness of the $p$-simplex and continuity implies $\max_{x\in\sigma}f_x$ achieves a minimum (so Problem~\ref{eq:socp} is well posed), and convexity of the $p$-simplex and strict convexity of $\max_{x\in\sigma}f_x$ then implies the minimum is unique.
\end{proof}

\subsection{Proof of Proposition~\ref{prop:solutions}} \label{app:solutions}
\begin{proof}
From Lemma~\ref{lem:well-posed} we know that $y_{\sigma,\tau}$ exists and is unique.
Let $r_{\sigma,\tau} = \max_{x\in\sigma}\norm{x-y_{\sigma,\tau}}$ and suppose $x'\in\sigma$ achieves this maximum, i.e. $\norm{x'-y_{\sigma,\tau}}=r_{\sigma,\tau}$.

By construction, we have $y_{\sigma,\tau}\in\tau\cap A_{x'}$ where $A_{x'}=\bigcap_{x\in\sigma\setminus x'} \{y\,:\,\norm{x'-y}\geq \norm{x-y}\}$.
Notice that $\tau\cap X_{x'}$ is convex and compact because $\tau$ is convex and compact and $\{y\,:\,\norm{x'-y}\geq \norm{x-y}\}$ is convex and closed for all $x\in\sigma\setminus x$.
Therefore, $y_{\sigma,\tau}$ is the unique minimum of $f_{x'}:\tau\cap A_{x'}\to\R$ defined by $y\mapsto\norm{x'-y}^2$ since $f_{x'}$ is continuous and strictly convex.

If $y_{\sigma,\tau}$ is in the interior of $\tau\cap A_{x'}$ as a subset of $\tau$ then $y_{\sigma,\tau}$ is a local minimum of $f_{x'}$ and therefore also the global minimum on the expanded domain $\tau$, which reduces to the first case of Proposition~\ref{prop:solutions}.

Otherwise $y_{\sigma,\tau}$ must be equidistant to multiple points in $\sigma$.
Let $\sigma'=\{x_0,\dots,x_{k'}\}=\mathrm{argmax}_{x\in\sigma}\norm{x-y_{\sigma,\tau}}$ so that $x'\in \sigma'$.
Clearly, $1\leq k'\leq n$ and $\norm{x_0-y_{\sigma,\tau}}=\cdots=\norm{x_{k'}-y_{\sigma,\tau}}$.
Rewriting and rearranging, for all $i=1,\dots,k'$ we have
\[
0=\norm{x_i-y_{\sigma,\tau}}^2-\norm{x_0-y_{\sigma,\tau}}^2 = \norm{x_i}^2 - \norm{x_0}^2 - 2(x_i-x_0)\cdot y_{\sigma,\tau},
\]
which are all linear equations in $y_{\sigma,\tau}$ (where $x_i$ and $x_0$ are constant).
Therefore, $y_{\sigma,\tau}$ solves the quadratic program
\[
\begin{aligned}
& \text{minimise} & & \norm{x_0-y}^2 \\
& \text{subject to} & & (x_i-x_0)^T y = \frac{1}{2}\left(\norm{x_i}^2-\norm{x_0}^2\right) & \forall i=1,\dots,k' \\
& & & y\in\tau. \\
\end{aligned}
\]
Writing $y=V_\tau\lambda_\tau$ to change coordinates for $y$ simplifies this problem in several ways.
First, we explicitly reduce the solution space to a subset of a $(k+1)$-dimensional linear space.
Second, we transform the constraint $y\in\tau$ into the linear constraint $\mathbf{1}^T\lambda_\tau=1$ and the convexity constraint $\lambda_\tau\geq \mathbf{0}$.
Third, we can rewrite the goal to be to minimise
\[
\norm{x_0-V_\tau\lambda_\tau}^2 = \norm{V_\tau\lambda_\tau}^2 - 2x_0\cdot (V_\tau\lambda_\tau) + \norm{x_0}^2 = \lambda_\tau^T(V_\tau^TV_\tau)\lambda_\tau - 2(V_\tau^T x_0)^T\lambda_\tau + \norm{x_0}^2.
\]
As $x_0$ is constant, this is equivalent to the minimisation goal in Problem~\ref{eq:qp}.
Finally, we can rewrite the remaining linear constraints as $(x_i-x_0)^T V_\tau \lambda_\tau = \frac{1}{2}\left(\norm{x_i}^2-\norm{x_0}^2\right)$ like in Problem~\ref{eq:qp}.

It only remains to show that $k'\leq k$, but this immediately follows from the fact that we have $k'+1$ linear constraints in $k+1$ variables and a non-empty solution space.
\end{proof}

\section{Implementation and experiments} \label{app:experiments}
\subsection{Implementation details}
We have implemented Algorithm~\ref{alg:pl-dowker} in Rust with Python bindings
To compute distances from points to a geometric simplex $\tau$, we calculate Equation~\ref{eq:edge-vertex} if $\tau$ is an edge, and for higher dimensions our implementation is heavily inspired by the Intel Embree library \cite{Woop2026RenderKit}.
To compute filtration values for other other (abstract) simplices in the Dowker complex, we calculate Equation~\ref{eq:edge-general} directly if $\tau$ is an edge or else solve Problem~\ref{eq:qp} using the Clarabel package, which is the state of the art interior point numerical solver for many convex optimisation problems.
Clarabel's default solver settings generally are fit for purpose, although we reduced \verb|max_step_fraction| to 0.98 (the default value is 0.99) to eliminate some rare cases for $\tau$ of dimension 3 and higher where the solver would not return a solution within 1000 iterations.
This did not appear to affect the performance in dimension 2.
Our code also has a contingency plan if Clarabel does not return a ``Solved'' status where we instead solve Problem~\ref{eq:socp} directly with a maximum of 2000 iterations.
This could theoretically occur when a solution is primal infeasible for a simplex which should have been added when sweeping one of its faces if not for the solvers error (although in practice this never occurred).
We used Gudhi for all persistent homology calculations in experiments and to compute alpha complexes.

\subsection{Comparison with \v Cech PH}
We constructed $X$ by sampling $N$ points independently from a uniform distribution on the unit $D$-cube, $X\subseteq [0,1]^D$, for different values of $N$ and $D$.
We generated $K$ by generating a Delaunay triangulation on $\{0,1\}^D$ using \verb|scipy.spatial.Delaunay|, and calculated the 1-Wasserstein and bottleneck distances between $PH_\bullet(\D(X,K))$ and $PH_\bullet(\alphaA(X))$ across various simulations, where $\alphaA(X)$ denotes the filtration of alpha complexes on $X$.
See \verb|accuracy-experiments.py| and \verb|cech-comparison.csv| in the associated GitHub repository for the code and raw data.

\subsection{Points and lines} \label{app:points-to-lines}
To generate $X$, we sampled $N$ uniform, independent and identically distributed points on the cube $[-2.5,2.5]^D$.
To generate $G$, we first generated vertices by sampling $N'$ independent points from a Normal distribution on $\R^d$ centered at the origin with radius $2$, added edges whenever two points were within a distance of $1.5$ (or added the single shortest edge when no such edges existed), and then removed isolated vertices which remained.
To generate $Y_\ep$, we first set $Y_\ep$ to be the vertices of $G$ and then, for any edge, added points evenly along the edge so that any two sampled points were separated by at most $\ep$.
For an edge of length $r$, this added $\lceil \frac{r}{\ep}\rceil-1$ points excluding boundary vertices, spaced in even intervals.
We then computed the time taken to compute the filtration of $\D(X,G)$ and $\D(X,Y_\ep)$ (measuring the time taken to create a \verb|SimplexTree| object in Gudhi), time to compute PH up to dimension $D-1$ for each, and the bottleneck and 1-Wasserstein distances between their persistence diagrams.
In recording the time to compute $\D(X,Y_\ep)$ we include both the time taken to generate the sample $Y_\ep$ as well as computing the filtration, since one feature of \verb|pl_dowker| is that we can forego a preprocessing step necessary when sampling data.
For $D=2$ we repeated these experiments 200 times for all combinations of $N\in\{10,20,50,100,150,200\}$, $N'\in\{20,35,50\}$ and $\ep\in\{0.05,0.1,0.2,0.3,0.4,0.5\}$.
See \verb|graph-points-experiments.py| and \verb|graph-points.csv| in the associated GitHub repository for the code and raw data.

We did not fix the number of points in $Y_\ep$ and instead focused on the density of the sample, since the point of subsampling in applications is to control how well $Y_\ep$ approximates $G$ and therefore control the bottleneck distance.
This means we do not undersample large edges and at the same time we do not needlessly oversample small edges.
We also ignored the geometry of $G$ in these experiments, since our goal was to evaluate computational speed in computing the filtration of $\D(X,G)$ compared to $\D(X,Y_\ep)$, and not whether $PH_\bullet(\D(X,G))$ is a good tool for this dataset.
This means that $Y_\ep$ may contain more points than strictly necessary to sample $G$ with $\frac{\ep}{2}$ density, with the goal of making a na\"ive and unbiased comparison of the worst-case complexity of both methods.

\begin{figure}[ht]
    \centering
    \includegraphics[width=0.25\linewidth]{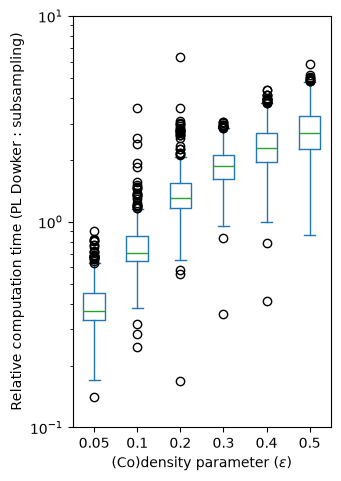}
    \includegraphics[width=0.39\linewidth]{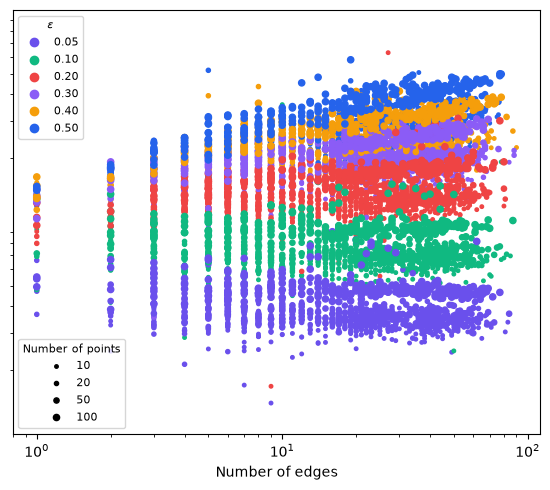} \\
    \includegraphics[width=0.3\linewidth]{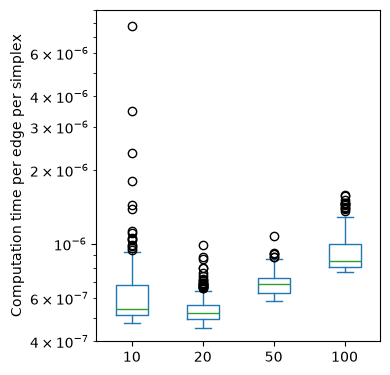}
    \includegraphics[width=0.3\linewidth]{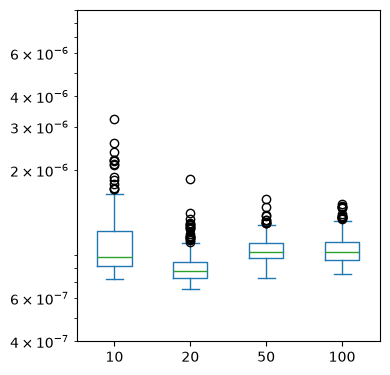}
    \caption{Computation times of the filtration of $\D(X,G)$ compared to $\D(X,Y_\ep)$ for simulations in $\R^3$. All panels are analogous to those in Figure~\ref{fig:graph-computation-time}.}
    \label{fig:graph-computation-time-3d}
\end{figure}

\begin{figure}[ht]
    \centering
    \includegraphics[width=0.3\linewidth]{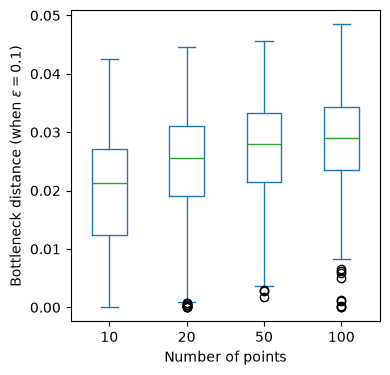}
    \includegraphics[width=0.3\linewidth]{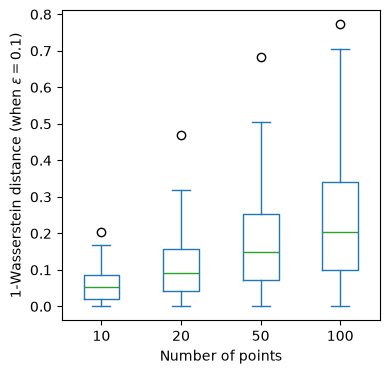}
    \caption{Bottleneck (left) and 1-Wasserstein distance (right) between $PH_\bullet(\D(X,G))$ and $PH_\bullet(\D(X,Y_{0.1}))$ against the number of points in $X$ for simulations in $\R^3$.}
    \label{fig:graph-computation-error-3d}
\end{figure}

For $D=3$ we repeated these experiments 100 times for all combinations of $N\in\{10,20,50,100\}$, $N'\in\{20,35,50\}$ and $\ep\in\{0.05,0.1,0.2,0.3,0.4,0.5\}$ to confirm that trends continued.
We ran fewer simulations in this case, because the added time required to compute filtration values of (abstract) 3-simplices (to calculate PH in dimension 2) took significantly longer than the filtration values of all other simplices.
Nevertheless, we did not observe any significantly different trends for $D=3$ compared to $D=2$.
Figure~\ref{fig:graph-computation-time-3d} presents the equivalent data to Figure~\ref{fig:graph-computation-time} in this set of experiments, and Figure~\ref{fig:graph-computation-error-3d} presents the equivalent data to Figure~\ref{fig:graph-computation-error}.

\subsection{Points and simplicial complexes} \label{app:points-to-simplicial}
To generate $X$, we once again generated a point cloud of $N$ points independently sampled from a uniform distribution on $[0,2]^D$.
To generate $K$, we first generated vertices by again sampling $N'$ points independently from a uniform distribution on $[0,2]^D$.
We then calculated the alpha complex filtration of these points using \verb|gudhi.AlphaComplex| and kept all maximal simplices of dimension $D$ if their filtration value $\alpha$ was below a fixed threshold, so that $K$ is the closure of these simplices.

\begin{figure}[ht]
    \centering
    \includegraphics[width=0.38\linewidth]{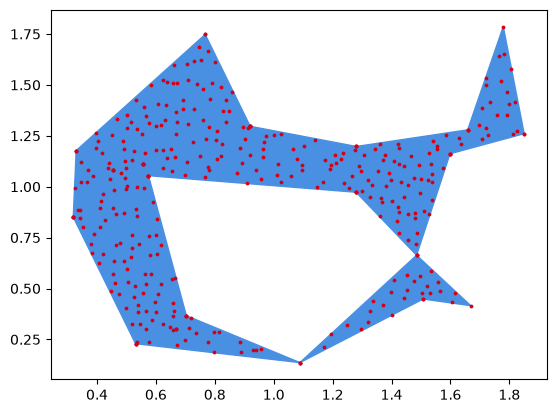}
    \caption{A 2-dimensional simplicial complex $K$ (blue) generated from an alpha complex in $\R^2$ with 20 vertices and $\alpha=0.4$, and a sampling $Y_\ep$ for $\ep=0.05$ generated by Sobol sequences (red).}
    \label{fig:sobol-sample}
\end{figure}

Unlike the case for edges, optimally sampling $D$-dimensional simplices is an NP-hard problem in general.
Therefore, to generate $Y_\ep$ we use a heuristic of sampling simplices with a low-discrepancy sequence to simulate an even covering, so that we expect all points on the simplex to be within $\ep$ of a point in $Y_\ep$ with high probability.
We first set $Y_\ep$ to be the vertices in $K$.
Then we sample $\lceil \frac{A}{\ep^D}\rceil$ points from a $D$-dimensional Sobol sequence generated from \verb|scipy.stats.pmc.Sobol|, where $A$ is the area if the simplex $\tau$ is a triangle or $A$ is the volume if $\tau$ is a tetrahedron.
Here $\frac{1}{\ep^D}$ is a proxy for the density of sampling from a simplex of area/volume $A$ (up to a constant, $\ep^D$ is the area/volume of a ball of radius $\ep$).
However, the Sobol sequence is on the domain $[0,1]^D$, so finally we apply a Dirichlet stick-breaking transformation to convert this to a sample of the simplex $\tau$.
If $\tau$ is a triangle the transformation is
\[
F_{\tau}(x,y) = V_\tau\begin{pmatrix} 1-\sqrt{x} \\ (1-y)\sqrt{x} \\ y\sqrt{x}\end{pmatrix},
\]
and if $\tau$ is a tetrahedron the transformation is
\[
F_{\tau}(x,y,z) = V_\tau\begin{pmatrix} 1-\sqrt[3]{x} \\ (1-\sqrt{y})\sqrt[3]{x} \\ (1-z)\sqrt{y}\sqrt[3]{x} \\ z\sqrt{y}\sqrt[3]{x}\end{pmatrix}.
\]
See \cite[Section~4]{osada2002shape} for more details, and see Figure~\ref{fig:sobol-sample} for an example of how this looks when $D=2$.

We then computed the time taken to compute the filtration of $\D(X,K)$ and $\D(X,Y_\ep)$ (time to create \verb|SimplexTree| in Gudhi), time to compute PH in dimensions 0 and 1, and the bottleneck and 1-Wasserstein distances between their persistence diagrams.
Again, in recording the time to compute $\D(X,Y_\ep)$, we include both the time taken to generate the sample $Y_\ep$ as well as computing the filtration.
For $D=2$ with $\alpha=0.4$ we repeated these experiments 100 times for all combinations of $N\in\{10,20,50,100,150,200\}$, $N'\in\{20,35,50\}$ and $\ep\in\{0.025,0.05,0.075,0.1,0.15,0.2\}$.
For $D=3$ and $\alpha=0.75$ we repeated these experiments 100 times for all combinations of $N\in\{10,20,50,100\}$, $N'\in\{20,35,50\}$ and $\ep\in\{0.075,0.1,0.125,0.15,0.175,0.2\}$.
See \verb|simplicial-points-experiments.py| and \verb|simplicial-points.csv| in the associated GitHub repository for the code and raw data.

\begin{figure}[ht]
    \centering
    \includegraphics[width=0.24\linewidth]{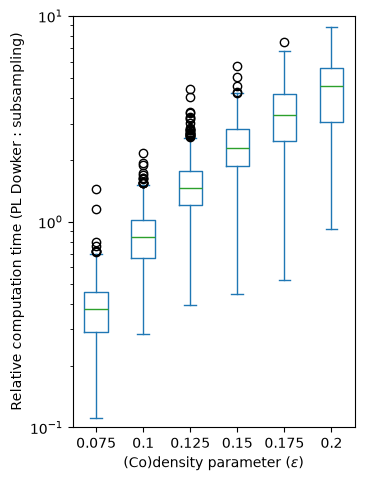}
    \includegraphics[width=0.391\linewidth]{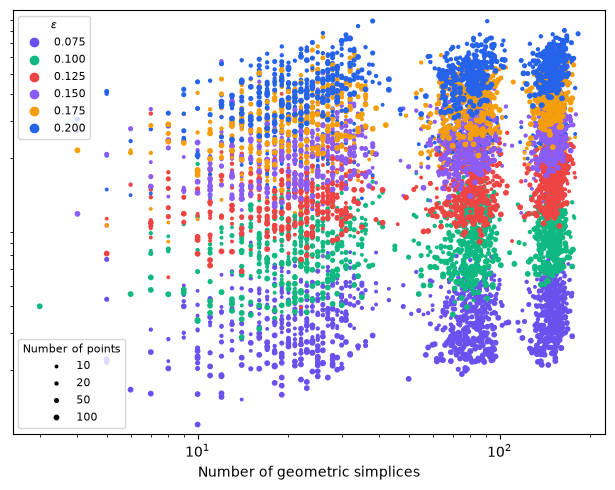} \\
    \includegraphics[width=0.3\linewidth]{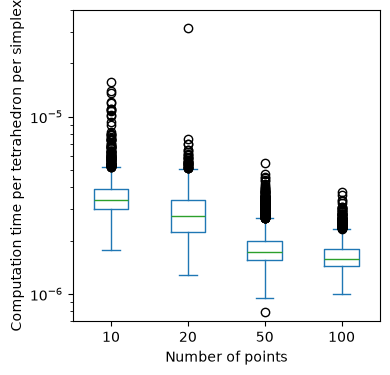}
    \includegraphics[width=0.3\linewidth]{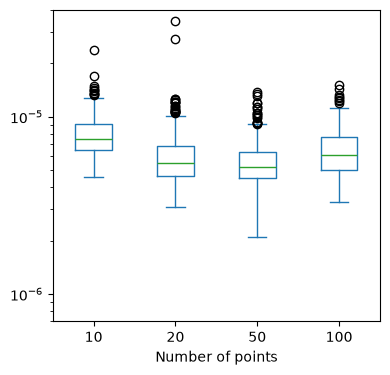}
    \caption{Computation times of the filtration of $\D(X,K)$ compared to $\D(X,Y_\ep)$ across 7200 simulations in $\R^3$. All panels are analogous to those in Figure~\ref{fig:2d-simplicial-computation-time}.}
    \label{fig:3d-simplicial-computation-time}
\end{figure}

\begin{figure}[ht]
    \centering
    \includegraphics[width=0.3\linewidth]{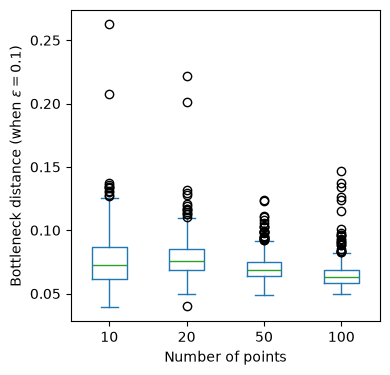}
    \includegraphics[width=0.3\linewidth]{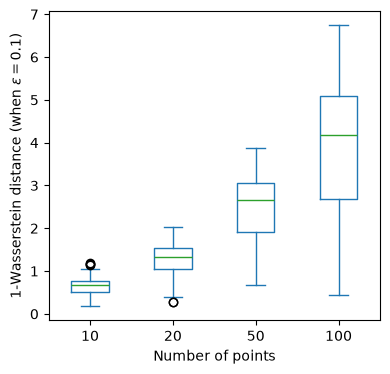}
    \caption{Bottleneck (left) and 1-Wasserstein distance (right) between $PH_\bullet(\D(X,K))$ and $PH_\bullet(\D(X,Y_{0.1}))$ against the number of points in $X$ for simulations in $\R^3$.}
    \label{fig:3d-simplicial-computation-error}
\end{figure}

We changed values of $\alpha$ and $\ep$ in $\R^3$ to better generate simulations computable in a reasonable time-frame which did were not trivially small.
The number of experiments was also smaller due to time considerations and because previous experiments did not indicate any significant new trends in this set of experiments.
As mentioned in Section~\ref{sec:points-to-simplicial}, the only noteworthy difference for $D=3$ compared to $D=2$ was that slightly denser samples of $K$ were required before \verb|pl_dowker| outperformed the subsampling method.
Figure~\ref{fig:3d-simplicial-computation-time} presents the equivalent data to Figure~\ref{fig:2d-simplicial-computation-time} in this set of experiments, and Figure~\ref{fig:3d-simplicial-computation-error} presents the equivalent data to Figure~\ref{fig:2d-simplicial-computation-error}.

\end{document}